\documentclass[11pt,final]{article}
\usepackage{silence}
\usepackage{varpack}
\usepackage{tabularray}
\usepackage{placeins}
\usepackage[font=small,labelfont=bf]{caption}
\usepackage{subcaption}
\usepackage{graphicx}
\RequirePackage{comment}
\RequirePackage[notref, notcite]{showkeys}

\usepackage[percent]{overpic}

\makeatletter 
\gdef\@fpheader{}
\makeatother

\title{Revisiting pair creation and vacuum decay \\
of large charged black holes}

\author{Ilija Rakic}

\affiliation{
Center for Quantum Mathematics and Physics (QMAP)\\
Department of Physics \& Astronomy, University of California, Davis, CA 95616 USA}

\emailAdd{irakic@ucdavis.edu}

\abstract{The transmission coefficient (or greybody factor) of a charged scalar wave equation and the resulting thermal emission spectrum of a large Reissner--Nordström black hole have been found long ago using the WKB method. Using recent advances in the confluent Heun equation connection problem, we extend these results for a near-extremal black hole so that they smoothly transition across the superradiant threshold frequency, where the WKB result breaks down. Additionally, the vacuum decay rate, which is closely related to the zero-temperature total emission rate (or pair-creation rate), has previously been calculated using effective action methods or directly from the flat-space Schwinger pair-creation rate. Directly from our transmission coefficient and emission spectrum, we compute the vacuum decay rate and the total emission rate, reproducing the results from the literature and generalizing them to non-small masses, i.e. beyond the Schwinger regime. Finally, the vacuum decay rate has also been calculated in AdS$_2$, which one would expect could be used to derive the near-extremal Reissner--Nordström rate. We show that this is not the case and argue why a purely AdS$_2$ analysis is insufficient.}

\begin{document}

\maketitle

\section{Introduction}\label{sec:intro}

The problem of Hawking radiation \cite{Hawking:1974rv,Hawking:1975vcx} has recently been revisited for near-extremal black holes \cite{Bai:2023hpd,Brown:2024ajk,Maulik:2025hax,Emparan:2025qqf,Biggs:2025nzs,Lin:2025wof,Emparan:2025sao,Betzios:2025sct,Rakic:2025svg,Luo:2026epp} following recent advances in low-dimensional models of quantum gravity \cite{Mertens:2022irh}. For most types of radiation, the problem of determining these quantum-gravity corrections to their spectra involves and is based on the conventional method for determining the semi-classical emission spectrum, which amounts to solving the wave equation to obtain the transmission coefficient (the greybody factor) and then using it in Hawking's formula. In contrast, for charged radiation from a large charged black hole, the total rate of creating pairs was derived by \cite{Brown:2024ajk} from an effective action using the worldline instanton approximation. Their result matched the earlier result obtained directly from Schwinger's flat-space formula, and it served as a basis for their study of quantum-gravity corrections to this rate. The goal of this work is to first revisit the calculation of the charged scalar emission spectrum of a large charged near-extremal black hole using wave equation techniques, and then to reproduce directly from it the total rates found earlier.

\subsubsection*{Emission spectrum}

There are two reasons for doing this. The first is that the spectrum is in itself valuable as it carries more refined information about the emission of individual modes. Furthermore, it cannot be obtained from the effective action, which can only yield total rates.

The charged scalar spectrum of a large Reissner--Nordström black hole has been determined in the literature, but the result is incomplete. The transmission coefficient of the charged scalar wave equation in this background has been calculated using the WKB approximation by \cite{Gibbons:1975kk}. This approximation and result break down in a small interval around the so-called superradiant threshold frequency, which will be discussed later. To the left of this frequency, WKB theory yields a transmission coefficient which is negative and exponentially small in the black hole size, whereas to the right it is positive and exponentially close to one. The WKB result does not show how the transition is made through this frequency. In particular, it cannot account for the fact that the transmission coefficient goes to zero at the superradiant threshold, which is a general property that it must satisfy. Furthermore, the spectral emission rate, obtained by inserting this problematic transmission coefficient into Hawking's formula, i.e., by multiplying by the bosonic statistical factor, as a result blows up around the threshold frequency.

This situation calls for a formula that smoothly interpolates between the two sides of the superradiant threshold. Recent developments in the connection problem of a confluent Heun equation \cite{Bonelli:2021uvf,Bonelli:2022ten} have led to a general equation for the transmission coefficient of any wave equation whose radial equation can be mapped onto this Heun equation. This was applied to near-extremal Reissner--Nordström by \cite{Maulik:2025hax,Betzios:2025sct,Rakic:2025svg,Luo:2026epp} to study the charged scalar emission spectrum at small charge. In this work, we use the equation from \cite{Bonelli:2021uvf,Bonelli:2022ten} to first calculate the transmission coefficient at large charge, in a small interval around the superradiant threshold, i.e., in the interval that is complementary to where the WKB result applies. Then, by matching to the WKB result in a small overlapping region, we extend our near-threshold result to the entire frequency range. This yields the following charged scalar transmission coefficient and emission spectrum for a large charged near-extremal black hole
\begin{equation}\label{eq:res1-a}
        \qquad \quad \
        \mathcal{T} =
        \frac
        {e^{(\omega - e \phi_\text{h})/T} -
        1}
        {e^{(\omega - e \phi_\text{h})/T} +
        e^{- 2 \pi (\text{Im} \, m_2 + \text{Im} \, a)}} \, ,
\end{equation}
\begin{equation}\label{eq:res1-b}
        2 \pi
        \frac{d^2 \langle N_\ell \rangle}{d\omega \, dt} =
        \frac{1}
        {e^{(\omega - e \phi_\text{h})/T} +
        e^{- 2\pi( \text{Im} \, m_2+ \text{Im} \, a )}} 
        \, ,
\end{equation}
\begin{equation*}
    \begin{split}
        \qquad \
        \text{Im} \, m_2 & =
        Q \left(- 2 \omega +
        e \right) \, ,
        \textcolor{white}{\Big]}
        \\
        \text{Im} \, a & = 
        Q \,
        \frac
        {2 \omega^2 - e \omega - m^2}
        {\sqrt{\scriptstyle \omega^2 - m^2}} -
        \frac{\ell (\ell + 1)}
        {2 Q \sqrt{\scriptstyle e^2 - m^2}} \, .
    \end{split}
\end{equation*}
where $(Q, T)$ are the black hole charge and temperature, $(m, e)$ the scalar mass and charge, $(\omega, \ell)$ the frequency and angular momentum of the mode, and $e \phi_\text{h}$ the superradiant threshold. Newton's constant can be restored in this equation by taking $\omega \to \sqrt{G} \omega$ and $m^2 \to G m^2$. Furthermore, for comparison with equations in the literature, note that the black hole horizon radius is given by $r_+ = \sqrt{G} Q$.

These equations exhibit the expected properties at the threshold frequency, and sufficiently far away from it, they reduce to the WKB result, which can be found in equations \eqref{eq:TWKB} and \eqref{eq:spectWKB}. Given that the size of the interval where WKB breaks down is determined by the temperature of the black hole, the WKB result can also be thought of as the zero-temperature limit of these equations. In figures \ref{fig:trans} and \ref{fig:spect}, we plot equations \eqref{eq:res1-a} and \eqref{eq:res1-b} at a few low temperatures together with the WKB result, to show how decreasing the temperature gradually makes our result approach the WKB result. We do not derive an equation beyond near-extremality, as this is one of the conditions required to simplify the equation from \cite{Bonelli:2021uvf,Bonelli:2022ten}.

\subsubsection*{Total emission rate and vacuum decay rate}

The second reason to revisit the total rate found in \cite{Brown:2024ajk} is to understand its exact relationship to the transmission coefficient and the resulting spectrum, which is not as clear in the effective action formalism, and to provide a complementary derivation of the total rate from the spectrum. Before we discuss our findings, let us first distinguish two different measures of total pair creation commonly discussed in the literature and explain how they can both be calculated from the spectrum within a single formalism.

When a strong enough background electric field is present, whether in flat or curved space, spontaneous pair creation will occur in a finite interval of frequencies. This is known as the Schwinger effect and it can be explained by what is known as the Klein mechanism (or formerly the Klein paradox) \cite{Hansen:1980nc,MANOGUE1988261}. For a scalar field, this interval is also where the phenomenon of superradiance occurs \cite{Zeldovich:1971ffh,Zeldovich:1972zqp,Starobinskii:1973vzb,Unruh:1974bw} (see \cite{Brito:2015oca} for a review), which is why it is also commonly called the superradiant interval. The probability that a pair with energy in this interval is created from the vacuum is determined by the transmission coefficient of its corresponding wave equation. When a black hole at a non-zero temperature is present, this effect involves additional thermal stimulation. From this probability, two measures of pair creation can be derived. One is the total emission rate (commonly just called the pair-creation rate), which is defined as the expected number of pairs produced per unit time. It is usually calculated at non-zero temperature and is given by Hawking's famous formula
\begin{equation}\label{eq:rate-a}
    \frac{d \langle N \rangle}{dt}
    = \frac{1}{2\pi}
    \sum_{\ell,m_\ell} \,
    \int_{0}^{\infty} d\omega \,
    \frac{\mathcal{T}}
    {e^{(\omega-e\phi_\text{h})/T}-1} \, ,
\end{equation}
where $\mathcal{T}$ is the transmission coefficient. The other is the vacuum decay rate, which is defined as the probability that the vacuum decays into any number of pairs per unit time. It is usually calculated at zero temperature using the effective action formalism. Alternatively, the vacuum decay rate can be computed directly from the transmission coefficient, i.e., the spectrum, using the following lesser-known equation
\begin{equation}\label{eq:rate-b}
    \Gamma
    = \frac{1}{2\pi}
    \sum_{n=1}^{\infty}
    \frac{(-1)^{n+1}}{n}
    \sum_{\ell,m_\ell} \,
    \int_{0}^{e \phi_\text{h}} d\omega \
    \mathcal{T}^{n}
    \, .
\end{equation}
Despite the close parallel between these two equations at zero temperature, they are not equal, in general. Only when the summand in \eqref{eq:rate-b} is small, which is the case for large-enough black holes, these equations are approximately equal, and as a result, they can be used interchangeably as a measure of total pair creation, which is what is commonly done in the literature.

Famously, the first to obtain the flat-space vacuum decay rate in a background electric field was Schwinger \cite{Schwinger:1951nm} using what can be thought of as an effective action calculation. Based on \cite{Coleman:1977py,Callan:1977pt}, the worldline instanton approximation for the effective action was introduced by \cite{Affleck:1981ag,Affleck:1981bma}, where it was used to reproduce Schwinger's result. In the context of black hole superradiance \cite{Unruh:1974bw} and the flat-space Klein paradox \cite{Hansen:1980nc,MANOGUE1988261}, it was shown that when a field is quantized in a background electric field, the probability of creating a pair from the vacuum in the superradiant interval can be calculated in terms of a transmission coefficient, which can then be used to calculate a total emission rate (at zero temperature). This formalism was applied to various potentials in flat space, each of which resulted in a Schwinger-like rate. The fact that the total emission rate and vacuum decay rate are different was first pointed out by \cite{Nikishov:1970br}, where equation \eqref{eq:rate-b} was first derived. This same point of view was taken by \cite{Kim:2000un} and later applied to the Reissner--Nordström black hole to discuss its vacuum decay rate in \cite{Kim:2004us}.

Let us now turn to our results for the total scalar\footnote{
For comparison with the literature, note that the fermionic rate is twice as large.
} emission rate and the vacuum decay rate of a charged black hole at zero temperature\footnote{
By zero temperature, we mean that the black hole is taken to be near-extremal $r_+ \, T \ll 1$, but the temperature is not below a certain quantum scale where quantum-gravitational corrections \cite{Iliesiu:2020qvm} kick in.
}, which is larger than a certain scale defined in \eqref{eq:Qstar}. Using the zero-temperature limit of the spectrum \eqref{eq:res1-b} and equations \eqref{eq:rate-a} and \eqref{eq:rate-b}, we find
\begin{equation}\label{eq:res2-a}
    \qquad \quad
        \frac{d \langle N \rangle}{dt} = \,
        \frac{e^2 - G m^2}
        { 8 \pi^3 G^\frac{1}{2} \!
        \left(
        e \!-\!
        \sqrt{ \scriptstyle e^2 - G m^2} \,
        \right) } \,
        e^{- 2 \pi Q \big( e -
        \sqrt{ \scriptstyle e^2 - G m^2} \, \big)} \, .
        \textcolor{white}{\Bigg]}
\end{equation}
\begin{equation}\label{eq:res2-b}
        \Gamma =
        \sum_{n=1}^\infty 
        \frac{(-1)^{n+1}}{n^3} \,
        \frac{e^2 - G m^2}
        { 8 \pi^3 G^\frac{1}{2} \!
        \left(
        e \!-\!
        \sqrt{ \scriptstyle e^2 - G m^2} \,
        \right) } \,
        e^{-2 n \pi Q
        \big( e -
        \sqrt{ \scriptstyle e^2 - G m^2} \, \big)} \, ,
        \textcolor{white}{\Bigg]}
\end{equation}
For comparison with the literature, note again that $r_+ = \sqrt{G} Q$. When the particle mass is taken to be small $\frac{G m^2}{e^2} \ll 1$ in these equations, we recover the results from the literature (see equations \eqref{eq:Gammalim} and \eqref{eq:emlim}). Outside of this small-mass regime, these equations clearly demonstrate that gravity enters this calculation even at zero temperature, and that these equations cannot be obtained purely from Schwinger's formula. We leave further discussion of the role of gravity in these equations for Section \ref{sec:disc}.

For the total emission rate, one of the earliest derivations of the small-mass limit of \eqref{eq:res2-a} was obtained in \cite{Hiscock:1990ex} by integrating Schwinger's formula over the Reissner--Nordström spacetime
(for earlier work using the same method, see \cite{1980ZhETF..78....3N}). The first to obtain the total emission rate from a transmission coefficient\footnote{
Their result seems to be missing a factor of two - it is twice that of a fermionic rate, thus four times the scalar rate.
} was \cite{Khriplovich:1999gm}, where the starting point was the WKB spectrum that we also used, but a different approximation was then applied, leading again to only the small-mass limit of \eqref{eq:res2-a}. In \cite{Gibbons:1975kk}, an attempt was also made, but it did not produce the correct constants in the prefactor. For the vacuum decay rate, the right-hand side of \eqref{eq:rate-b} was written down in \cite{Kim:2004us} and the spectrum from \cite{Khriplovich:1999gm} was referenced, but it was claimed that this results in the probability per unit spacetime volume, i.e., the vacuum decay rate per unit volume. Finally, as mentioned earlier, the small mass limit of equation \eqref{eq:res2-b} was obtained in \cite{Brown:2024ajk} from the effective action.

One additional goal of this work is to compare our results with the vacuum decay rate of AdS$_2$, which has been calculated by \cite{Comtet:1984mm,Pioline:2005pf} from the effective action through the heat kernel, which is exactly known in this background. Given that the near-horizon region of near-extremal Reissner--Nordström has an AdS$_2 \times \mathcal{S}^2$ structure, one would expect that this result could be used to derive the full vacuum decay rate given in equation \eqref{eq:res2-b}. We will find that the AdS$_2$ analysis can reproduce the correct leading behavior, but not the prefactor in equations \eqref{eq:res2-b}.

Although separate elements of this analysis appear scattered throughout the literature, we hope to tie them together in this work. The point of view that we take is that both equations \eqref{eq:rate-a} and \eqref{eq:rate-b}, usually obtained using fairly different methods, are equally good measures of the same underlying fundamental process, which is pair creation in the background of a charged black hole whose probability is determined by a transmission coefficient. At non-zero temperature, when the electric field is not strong enough, i.e. no superradiant interval exists, Hawking's formula still yields pair creation, which comes from the modes being thermally populated near the horizon. When the temperature is zero, but the electric field is strong, pairs are created with energies in the superradiant interval, but this should not be thought of as purely the flat-space Schwinger effect, as indicated by the gravitational corrections in our equations. When both the temperature is non-zero and a superradiant interval exists, both effects are present and cannot be disentangled. From this point of view, the effective action takes a secondary role in this story, serving as an additional way to determine only the total pair creation. Given that it is obtained by path-integrating out the scalar field, it does not carry information about individual modes, and thus cannot give the spectrum.

\subsubsection*{Outline}

In Section \ref{sec:pair}, we review the quantization of a scalar field in the Reissner--Nordström spacetime and provide a parallel derivation of equations \eqref{eq:rate-a} and \eqref{eq:rate-b} for the total emission rate and the vacuum decay rate. In \ref{ss:Klein}, we explain the Klein mechanism. We start by introducing the up-in set of solutions to the wave equation and the down-out solutions. We then show how the presence of a background electric field can lead to the existence of the Klein or superradiant interval of frequencies where both solutions of positive and negative norm exist at a given frequency. This is what after quantization leads to pair creation. To quantify this effect, we introduce the Bogoliubov coefficients, which relate the up-in to the down-out solutions, and we calculate these coefficients in terms of the reflection and transmission coefficients. We use the Bogoliubov coefficients in \ref{ss:prob} to calculate the probability of producing a pair from the vacuum and the vacuum persistence probability, which we express in terms of the reflection and transmission coefficients. These probabilities are then used in \ref{ss:vacrate} and \ref{ss:emrate} to define the vacuum decay rate and total emission rate and to express them in terms of the transmission coefficient as in \eqref{eq:rate-a} and \eqref{eq:rate-b}.

In Section \ref{sec:spec}, we derive equations \eqref{eq:res1-a} and \eqref{eq:res1-b} for the transmission coefficient and resulting emission spectrum of a charged scalar in Reissner--Nordström in the large charge limit. In \ref{ss:Heun}, we calculate the transmission coefficient at near-extremality and in an interval around the superradiant threshold frequency, starting from the confluent Heun equation connection formulae from \cite{Bonelli:2021uvf,Bonelli:2022ten}. In \ref{ss:largeQ}, we take the large charge limit of this equation. In \ref{ss:extend}, we review the WKB transmission coefficient. Then, by matching the near-threshold and WKB results in an overlapping region, we obtained a transmission coefficient and emission spectrum that apply over the entire frequency range. In \ref{ss:plots}, we present plots of these equations.

In Section \ref{sec:total}, we derive equations \eqref{eq:res2-a} and \eqref{eq:res2-b} for the vacuum decay and total emission rates at zero temperature. In \ref{ss:Gamma-sp}, this is done from the zero-temperature transmission coefficient using \eqref{eq:rate-a} and \eqref{eq:rate-b}. In \ref{ss:Gamma-AdS2}, we compare this result to a vacuum decay rate that we derive directly from the AdS$_2$ result of \cite{Pioline:2005pf}. We find that they disagree, and we argue why a pure AdS$_2$ analysis is unable to reproduce the full near-extremal Reissner--Nordström vacuum decay rate. In \ref{ss:Gamma-Schw}, the small-mass limit of the rates is derived by integrating Schwinger's flat-space formula, both for the full Reissner--Nordström and in its near-horizon region, which gives further insight into why the AdS$_2$ analysis is unable to reproduce the full rate.

In Section \ref{sec:disc}, we end with a more detailed discussion of the exact role that gravity plays in the rates that we derive. We also discuss a possible future research direction motivated by the discrepancy that we found between the near-extremal Reissner--Nordström vacuum decay rate and the one from AdS$_2$.

\section{Pair creation by black holes}\label{sec:pair}

Let us recall the Reissner--Nordström solution to the Einstein-Maxwell equations, which describes a black hole with mass $M$ and charge $Q$. It consists of the metric given by
\begin{equation}\label{}
    ds^2_{\text{}} =
    -f \, dt^2 +
    \frac{dr^2}{f} +
    r^2 \, d\Omega^2_2 \, ,
    \qquad
    f = 1 - \frac{2 G M}{r} + \frac{G Q^2}{r^2}
    \, ,
\end{equation}
or alternatively written in terms of the inner and outer horizon radii as follows
\begin{equation}\label{}
    f = \frac{(r-r_+) \, (r-r_-)}{r^2} \, ,
    \qquad
    r_\pm = G M \pm \sqrt{G^2M^2-GQ^2} \, ,
\end{equation}
and the vector potential given by
\begin{equation}\label{eq:vectpot}
    A_\mu \, dx^\mu =
    \phi \, dt \, ,
    \qquad
    \phi =
    \frac{Q}{r}
    \, .
\end{equation}
Additional thermodynamic variables that are used to parameterize this solution are the temperature and the potential at the horizon given by
\begin{equation}\label{}
    T =
    \frac{r_+-r_-}{4 \pi r_+^2} \, ,
    \qquad
    \phi_\text{h} = \frac{Q}{r_+} \, .
\end{equation}
Near extremality, i.e. at low temperatures, we will parameterize everything in canonical ensemble variables, $(Q, T)$ and perform low temperature expansions in $\sqrt{G} Q T \ll 1$. For later use, we note that the mass, radii and potential at the horizon to next-to-leading order in temperature are given by
\begin{equation}\label{eq:nearextexp}
    \begin{split}
        M & = \frac{Q}{\sqrt{G}} +
        2 \pi^2 G^{\frac{3}{2}} Q^3 T^2 \, ,
        \\
        r_\pm & = \sqrt{G} Q \pm 2 \pi G Q^2 T \, ,
        \qquad
        \\
        \phi_\text{h} & = \frac{1}{\sqrt{G}} - 2 \pi Q T \, .
    \end{split}
\end{equation}

A scalar field with mass $m$ and charge $e$ satisfies the Klein-Gordon wave equation given by
\begin{equation}\label{eq:waveeq}
    \left( D_\mu \, D^\mu +
    m^2 \, \right) \Phi =
    0 \, ,
    \qquad
    D_\mu =
    \nabla_\mu - i e A_\mu \, .
\end{equation}
We look for solutions of this equation that take the following form
\begin{equation}\label{}
    \Phi(t,r,\theta,\phi) =
    e^{- i \omega t} \,
    \frac{R_{\omega \ell}(r)}{r} \,
    Y_{\ell m_\ell}(\theta,\phi) \, ,
\end{equation}
where $\omega$ is the frequency, $R_{\omega \ell}(r)$ the radial wavefunction, and $Y_{\ell m_\ell}$ the spherical harmonics. Therefore, this problem reduces to solving the radial equation, which can be written as follows
\begin{equation}\label{eq:radeq}
    \frac{d^2 R}{dr_*^2} +
    V_\text{eff} \, R =
    0 \, ,
\end{equation}
where we have introduced the standard tortoise coordinate $dr_* = \frac{dr}{f}$. The effective potential of the radial equation is given by
\begin{equation}\label{eq:Veff}
    V_\text{eff} =
    \left( \omega  - e \phi \right)^2 -
    f \left( m^2 +
    \frac{\ell(\ell+1)}{r^2} +
    \frac{f'}{r} \right) \, .
\end{equation}
Going forward, we set $G=1$.

\subsection{Pair creation via Klein mechanism}\label{ss:Klein}

In quantum field theory, whether in flat or curved space, when a background electric field is present, it can lead to pair creation. Our treatment of this effect, which is called the Klein mechanism, is most closely based on \cite{Hansen:1980nc,MANOGUE1988261}.

Let us start by considering the following solutions to the wave equation \eqref{eq:waveeq} There are two independent solutions to the radial wave equation \eqref{eq:radeq} at each $(\omega, \ell, m_\ell)$. One complete set of solutions consists of the up and in solutions, which are defined by the following boundary conditions
\begin{equation}\label{eq:upinsol}
    \begin{split}
        \Phi_{\omega \ell m_\ell \, \text{u}}
        & =
        N_{\text{u}} \,
        e^{- i \omega t} \,
        Y_{\ell m_\ell} \,
        \begin{cases}
            e^{+ i k_\text{h} r_*} +
            r_{\text{u}} \, e^{- i k_\text{h} r_*} \, , &
            r_* \rightarrow -\infty \\
            t_{\text{u}} \, e^{+ i k r_*} \, , &
            r_* \rightarrow  +\infty \, ,
        \end{cases}
        \\
        \Phi_{\omega \ell m_\ell \, \text{i}}
        & =
        N_{\text{i}} \,
        e^{- i \omega t} \,
        Y_{\ell m_\ell} \,
        \begin{cases}
            t_{\text{i}} \, e^{- i k_\text{h} r_*} \, ,
            &
            r_* \rightarrow -\infty
            \\
            e^{- i k r_*} +
            r_{\text{i}} \, e^{+ i k r_*} \, , &
            r_* \rightarrow  +\infty \, .
        \end{cases}
    \end{split}
\end{equation}
Another set consists of the down and out solutions
\begin{equation}\label{eq:downoutsol}
    \begin{split}
        \Phi'_{\omega \ell m_\ell \, \text{d}}
        & =
        N_{\text{d}} \, 
        e^{- i \omega t} \,
        Y_{\ell m_\ell} \,
        \begin{cases}
            p_{\text{d}} \,
            e^{+ i k_\text{h} r_*} +
            e^{- i k_\text{h} r_*} \, , &
            r_* \rightarrow -\infty
            \\
            q_{\text{d}} \,
            e^{- i k r_*} \, , &
            r_* \rightarrow  +\infty \, ,
        \end{cases}
        \\
        \Phi'_{\omega \ell m_\ell \, \text{o}}
        & =
        N_{\text{o}} \,
        e^{- i \omega t} \,
        Y_{\ell m_\ell} \,
        \begin{cases}
            p_{\text{o}} \,
            e^{+ i k_\text{h} r_*} \, ,
            &
            r_* \rightarrow -\infty
            \\
            q_{\text{o}} \,
            e^{- i k r_*} +
            e^{+ i k r_*} \, , &
            r_* \rightarrow  +\infty \, .
        \end{cases}
    \end{split}
\end{equation}
For brevity, we will use the following compact notation
\begin{equation}
    \alpha = (\omega, \ell, m_\ell) \, ,
    \qquad
    i = \{ \text{u}, \text{i} \} \, ,
    \qquad
    i' = \{ \text{d}, \text{o} \} \, .
\end{equation}
Let us discuss the different pieces that go into defining these solutions. The normalization constants are found to be
\begin{equation}
    N_{\text{i}} =
    N_{\text{o}} =
    \frac{1}{\sqrt{4 \pi k}} \, ,
    \qquad
    N_{\text{u}} =
    N_{\text{d}} =
    \frac{1}{\sqrt{4 \pi k_\text{h}}} \, .
\end{equation}
These equations are determined with respect to the inner product that will be defined shortly. The wave numbers at the horizon and at asymptotic infinity satisfy the following equations
\begin{equation}\label{eq:ksq}
    \begin{split}
        k_\text{h}^2 & =
        V_\text{eff}(r_*\rightarrow-\infty) =
        \left(\omega-e\phi_\text{h}\right)^2 \, ,
        \\
        k^2 & =
        V_\text{eff}(r_*\rightarrow+\infty) =
        \omega^2 - m^2 \, .
    \end{split}
\end{equation}
When taking the square root, the sign is determined by the physical requirement that the group velocity $v_\text{g} = \frac{d\omega}{dk}$ be positive. Note that this does not necessarily mean that the phase velocity $v_\text{p} = \frac{\omega}{k}$ will also be positive. This results in
\begin{equation}
    \textcolor{black}{
    k_\text{h} =
    \omega - e \phi_\text{h} \equiv
    \omega_\text{e}
    \, ,
    }
    \qquad
    k = \text{sgn}(\omega) \sqrt{\omega^2 - m^2} \, ,
\end{equation}
We will refer to the combination $\omega-e\phi_\text{h}$  as the near-horizon effective frequency and denote it with $\omega_\text{e}$, whereas $e\phi_\text{h}$ will be called the superradiant threshold frequency. Equation \eqref{eq:upinsol} also defines the up and in reflection amplitudes $r_\text{u}, r_\text{i}$ and the transmission amplitudes $t_\text{u}, t_\text{i}$. Similarly \eqref{eq:downoutsol} defines the $p$ and $q$ amplitudes that will not be used. These amplitudes are used to define the reflection and the transmission coefficient (also known as the greybody factor) as follows
\begin{equation}\label{eq:RTdef}
    \begin{split}
        \mathcal{R}_\text{i} & =
        |r_\text{i}|^2 \, ,
        \qquad
        \mathcal{T}_\text{i} =
        \frac{\omega_\text{e}}{k} \, |t_\text{i}|^2 \, ,
        \\
        \mathcal{R}_\text{u} & =
        |r_\text{u}|^2\, ,
        \qquad
        \mathcal{T}_\text{u} =
        \frac{k}{\omega_\text{e}} \, |t_\text{u}|^2 \, .
    \end{split}
\end{equation}
Note that the reflection and transmission amplitudes and coefficients are all functions of $\omega$ and $\ell$, but these labels have been omitted.

The standard inner product on the space of solutions of the wave equation is given by
\begin{equation}\label{}
    (u_{1},
    u_{2}) =
    - i \int d \Sigma_\mu \,
    \left(
    u_1^* \, D^\mu u_2 - (D^\mu u_1)^* \, u_2
    \right) \, .
\end{equation}
Each solution that we defined has a definite sign of its norm with respect to this inner product. This is determined by its frequency and is given by $\text{sgn}(\omega - e \phi)$, where $\phi$ is evaluated either at the horizon or at asymptotic infinity. For the up-in solutions, the following is found
\begin{equation}\label{eq:inprod-ui}
    \begin{split}
        (\Phi_{\alpha_1 \, \text{u}},
        \Phi_{\alpha_2 \, \text{u}}) & =
        \delta_{\alpha_1 \alpha_2} \,
        \text{sgn}(\omega - e \phi_\text{h}) \, ,
        \\
        (\Phi_{\alpha_1 \, \text{i} \,},
        \Phi_{\alpha_2 \, \text{i} \,}) & =
        \delta_{\alpha_1 \alpha_2} \,
        \text{sgn}(\omega) \, ,
        \\
        (\Phi_{\alpha_1 \, \text{u}},
        \Phi_{\alpha_2 \, \text{i} \,}) & =
        0 \, ,
    \end{split}
\end{equation}
and for the down-out solutions we have
\begin{equation}\label{eq:inprod-do}
    \begin{split}
        (\Phi'_{\alpha_1 \, \text{d}},
        \Phi'_{\alpha_2 \, \text{d}}) & =
        \delta_{\alpha_1 \alpha_2} \,
        \text{sgn}(\omega - e\phi_\text{h}) \, ,
        \\
        (\Phi'_{\alpha_1 \, \text{o}},
        \Phi'_{\alpha_2 \, \text{o}}) & =
        \delta_{\alpha_1 \alpha_2} \,
        \text{sgn}(\omega) \, ,
        \\
        (\Phi'_{\alpha_1 \, \text{d}},
        \Phi'_{\alpha_2 \, \text{o}}) & =
        0 \, .
    \end{split}
\end{equation}

Related to the inner product is the radial equation Wronskian of two solution
\begin{equation}
    W[R_1,R_2] =
    R_1 \, \partial_{r_*} R_2 -
    \, \partial_{r_*} R_1 \, R_2 \, .
\end{equation}
The fact that it is conserved can be used to establish the following four equations that relate the reflection and transmission amplitudes
\begin{equation}\label{eq:Wron}
    \begin{split}
        \omega_\text{e} -
        \omega_\text{e} \, |r_\text{u}|^2 & =
        k \, |t_\text{u}|^2 \, ,
        \\
        \omega_\text{e} \, |t_\text{i}|^2 & =
        k -
        k \, |r_\text{i}|^2 \, ,
        \\
        \omega_\text{e} \,
        t_\text{i} & =
        k \, t_\text{u} \, ,
        \\
        - \omega_\text{e} \,
        r_\text{u}^* \,
        t_\text{i} & =
        k \,
        r_\text{i} \,
        t_\text{u}^* \, .
    \end{split}
\end{equation}
If the amplitudes of one solutions are known, either the in or up, then the amplitudes of the other can be found using the bottom two equations. Furthermore, this implies that the reflection coefficients and the transmission coefficients \eqref{eq:RTdef} of the up and the in solution are equal. Thus, we will denote them with just $\mathcal{R}$ and $\mathcal{T}$.

Let us consider the frequency dependence of equations \eqref{eq:inprod-ui} and \eqref{eq:inprod-do}. When the background electric field is turned off, i.e. $\phi=0$, the standard result from quantum field theory is obtained, that positive and negative frequency solutions have positive and negative norm, respectively. When an electric field is present, these equations show that it is possible that there exist frequencies at which one solution has a positive norm and the other one has a negative norm. Let us determine under what conditions this is the case and what is the corresponding interval of frequencies. Given that the second term in the effective potential is positive, we can rewrite it as follows
\begin{equation}
    V_\text{eff} =
    \left( \omega - e \phi \right)^2 -
    m_\text{eff}^2 \, .
\end{equation}
For propagating waves to exist, we must have $V_\text{eff} \geq 0$ at that end of the interval, where the solution is coming from, otherwise the wavenumber equation \eqref{eq:ksq} would not have a real solution. This will be true whenever one of the following two conditions is satisfied.
\begin{equation}\label{eq:omegacond}
    \begin{split}
        \omega - e \phi \geq
        + \, m_\text{eff} \, ,
        \\
        \omega - e \phi \leq
        - \, m_\text{eff} \, .
    \end{split}
\end{equation}
where $\phi$ and $m_\text{eff}$ are evaluated at the end of the interval from which the wave is coming from. This implies the standard result that all frequencies except the interval $[-m,+m]$ are allowed. Furthermore, the norm equations \eqref{eq:inprod-ui} and \eqref{eq:inprod-do} imply that a solution satisfying the condition in the top row of \eqref{eq:omegacond} will have a positive norm, and one satisfying the bottom condition will have a negative norm. Let us apply this to the interval of frequencies where the up solution has a negative norm and the in solution has a positive norm. This is called the Klein (or the superradiant) interval and from \eqref{eq:omegacond} we find it to be given by
\begin{equation}\label{}
    m \leq
    \omega \leq
    e \phi_\text{h} \, .
\end{equation}
This equation implies that a necessary condition for the Klein interval to exist is the following
\begin{equation}\label{}
    m \leq e \phi_\text{h} \, .
\end{equation}
In other words, the electric field of the black hole must be strong enough. We must also have $eQ > 0$, but if the opposite were true, we would just swap the up and in solutions, which would amount to swapping what we call the particle and the anti-particle. At all remaining frequencies outside of the Klein interval, the up and in solutions will either both have a positive norm or both have a negative norm. Finally, equation \eqref{eq:inprod-do} shows that in the Klein interval, the down solution will have a negative norm and the out solution will have a positive norm.

The existence of the Klein interval can be quantified through the Bogoliubov coefficients. Given that the in-up solutions and the down-out solutions each form a complete set, we can write one set as a linear combination of the other. To do so, let us label the positive norm solutions with $\Phi \to u$ and the negative norm solutions with $\Phi \to v$. Thus, we have at each $(\omega, \ell, m_\ell)$ the following
\begin{equation}\label{eq:uprimu}
    \begin{split}
        u'_{\alpha i'} & =
        \sum_{i} \alpha_{i' i} \, u_{\alpha i} +
        \sum_{i}  \beta_{i' i} \, v_{\alpha i} \, ,
        \\
        v'_{\alpha i'} & =
        \sum_{i} \gamma_{i'i} \, u_{\alpha i} +
        \sum_{i} \epsilon_{i'i} \, v_{\alpha i} \, .
    \end{split}
\end{equation}
The coefficients $\alpha_{i'i}, \beta_{i'i}, \gamma_{i'i}, \epsilon_{i'i}$ in this linear combination are the Bogoliubov coefficients, which depend on $\omega$ and $\ell$, but these labels have been omitted. Outside of the Klein interval, when $\omega > e \phi_\text{h}$, only positive norm solutions exist and equation \eqref{eq:uprimu} implies that $\beta_{i' i}=0$. When $\omega < - m$, only negative norm solutions exist and this equation implies that $\gamma_{i' i} = 0$. Using the inner product, the remaining non-zero Bogoliubov coefficient are found to be
\begin{equation}\label{eq:Bogrt-nK}
    \begin{split}
        \alpha_{\text{oi}} =
        r_\text{i}^* \, ,
        \quad
        \alpha_{\text{ou}} =
        \sqrt{\tfrac{k}{|\omega_\text{e}|}} \,
        t_\text{u}^* \, ,
        \qquad
        \epsilon_{\text{oi}} =
        r_\text{i}^* \, ,
        \quad
        \epsilon_{\text{ou}} =
        \sqrt{\tfrac{k}{|\omega_\text{e}|}} \,
        t_\text{u}^* \, ,
        \\
        \alpha_{\text{di}} =
        \sqrt{\tfrac{|\omega_\text{e}|}{k}} \,
        t_\text{i}^* \, ,
        \quad
        \alpha_{\text{du}} =
        r_\text{u}^* \, ,
        \qquad
        \epsilon_{\text{di}} =
        \sqrt{\tfrac{|\omega_\text{e}|}{k}} \,
        t_\text{i}^* \, ,
        \quad
        \epsilon_{\text{du}} =
        r_\text{u}^* \, .
    \end{split}
\end{equation}
Inside of the Klein interval, at each frequency there is one positive and one negative norm solution. This is true, both among the up-in solutions and among the down-out solutions. This results in the following non-zero Bogoliubov coefficients to be found
\begin{equation}\label{eq:Bogrt-K}
    \begin{split}
        \alpha_{\text{oi}} =
        r_\text{i}^* \, ,
        \quad
        \beta_{\text{ou}} =
        - \sqrt{\tfrac{k}{|\omega_\text{e}|}} \,
        t_\text{u}^* \, ,
        \\
        \gamma_{\text{di}} =
        - \sqrt{\tfrac{|\omega_\text{e}|}{k}} \,
        t_\text{i}^* \, ,
        \quad
        \epsilon_{\text{du}} =
        r_\text{u}^* \, .
    \end{split}
\end{equation}

Let us now quantize this theory. The standard procedure of canonical quantization consists of associating the positive norm solutions with particle creation and annihilation operators and the negative norm solutions with anti-particles. These are then used to define the vacuum state and to build multi-particle states on top of it. The up-in set and the down-out set each define their corresponding operators and vacua. The Bogoliubov equation \eqref{eq:uprimu} between these two sets of solutions implies the following linear relationship between the corresponding creation and annihilation operators
\begin{equation}\label{eq:aprima}
    \begin{split}
        a'_{\alpha i'} & =
        \sum_{i} \alpha^*_{i'i} \, a_{\alpha i} -
        \sum_{i} \beta^*_{i'i} \, b^{\dagger}_{\alpha i} \, ,
        \\
        b'_{\alpha i'} & =
        -\sum_{i} \gamma_{i'i} \, a^{\dagger}_{\alpha i} +
        \sum_{i} \epsilon_{i'i} \, b_{\alpha i} \, .
    \end{split}
\end{equation}
These equations can be inverted which results in the following
\begin{equation}\label{eq:aaprim}
    \begin{split}
        a_{\alpha i} & =
        \sum_{i'} \alpha_{i'i} \, a'_{\alpha i'} +
        \sum_{i'} \gamma_{i'i} \, b'^{\dagger}_{\alpha i'} \, ,
        \\
        b_{\alpha i} & =
        \sum_{i'} \beta_{i'i}^* \, a'^{\dagger}_{\alpha i'} +
        \sum_{i'} \epsilon_{i'i}^* \, b'_{\alpha i'} \, .
    \end{split}
\end{equation}
There are additional equations that relate these coefficients, such as those coming from requiring that the operators satisfy the bosonic commutation relations. These will not be needed these, since we know how to express the Bogoliubov coefficients in terms of the reflection and transmission amplitudes, and we know how those are related through the Wronskian equations \eqref{eq:Wron}.

In quantum field theory, the standard way to describe scattering is through the S-matrix formalism, which through equations \eqref{eq:aprima} and \eqref{eq:aaprim} can be expressed in terms of the Bogoliubov coefficients. For particles with energies outside of the Klein interval, these equations imply that only processes with the same number of particles or anti-particles in the in and out states are allowed. For particles inside of the Klein interval, the appearance of the extra creation operators in equation \eqref{eq:aprima} is what will be responsible for the production of extra pairs in any given process. Thus, pair creation is encoded in the existence of non-zero $\beta$ and $\gamma$ Bogoliubov coefficients.

Before we move on, let us comment on the relationship between the existence of a Klein interval and the phenomenon of superradiance. The existence of a Klein interval amounts to having solutions with different signs of their norm, which through quantization implies pair creation. At the same time, note that the equation for the transmission coefficient \eqref{eq:RTdef} implies that it is negative in the Klein interval. This fact, together with the fact that equation \eqref{eq:Wron} can be rewritten as follows
\begin{equation}\label{eq:probcons}
    \mathcal{R} + \mathcal{T} = 1 \, ,
\end{equation}
implies that the reflection coefficient is greater than one in the Klein interval. In other words, the reflected wave has a larger amplitude than the incident wave. This effect is called superradiance. The fact that the existence of a Klein interval also implies superradiance turns out only to be true for bosons. For fermions, a Klein interval can also exist, which leads to fermionic pair creation, but the transmission coefficient never becomes negative and as a result the reflection coefficient stays below one. Therefore, superradiance cannot occur for fermions. For a clear discussion, see \cite{MANOGUE1988261}. There, the fermion analogue of equation \eqref{eq:probcons} is given, which has $\omega_\text{e}$ replaced by $|\omega_\text{e}|$, which implies a positive transmission coefficient. Going forward, we will usually refer to the Klein interval as the superradiant interval, as is more common in the literature.

\subsection{Probability of creating a pair}\label{ss:prob}

A physical black hole at non-zero temperature would have the up modes start in a thermal state, i.e. the Unruh state \cite{Unruh:1976db}. In this subsection and the next, we will focus on vacuum pair creation, thus all equation that we derive can be thought of as applying to a zero-temperature black hole.

The amplitude and probability of any process can be found using the Bogoliubov equations \eqref{eq:aprima} and \eqref{eq:aaprim}. Let us first consider the creation of a single pair from the vacuum. The amplitude for this process is given by
\begin{equation}\label{eq:pairampl}
    S_{\alpha-\text{pair}} =
    \langle 0' |
    b'_{\alpha \text{d}} \, a'_{\alpha \text{o}}  |
    0 \rangle \, .
\end{equation}
where the initial state is the up and in vacuum $| 0 \rangle $, and the final state is the down and out vacuum $| 0' \rangle $ with particle and anti-particle creation operators acting on it. Squaring this equation gives the probability, which we will write as follows
\begin{equation}\label{eq:pairprob}
    | S_{\alpha-\text{pair}} |^2 = w_{\alpha} \, C \, .
\end{equation}
On the right hand side, the latter factor is the vacuum to vacuum transition probability (the vacuum persistence probability) defined as follows
\begin{equation}\label{eq:vacpers}
    C = |\langle 0' | 0 \rangle |^2 \, .
\end{equation}
The remaining factor $w_\alpha$ we refer to as the relative probability. Note that the probability of creating any number of pairs from the vacuum can also be written in terms of $w_\alpha$.

Notice first that when the $\beta_{i'i}$ and $ \gamma_{i'i} $ Bogoliubov coefficients are zero, equation \eqref{eq:aprima} immediately gives zero for the pair creation probability \eqref{eq:pairampl}. Thus, pairs are only created with energies in the superradiant interval, confirming what was said earlier. Furthermore, in equation \eqref{eq:pairampl}, the combination of the particle operator being out and the anti-particle operator being down is determined by the norm of these solutions in the superradiant interval, which we said comes from taking $eQ>0$. If we had taken the opposite, the particle and anti-particle operators would be swapped, but physically we would still end up with the same charge being repelled outward by the black hole.

The relative probability can be found as follows. We can use equation \eqref{eq:aaprim} to write a down-out particle operator in terms of a down-out anti-particle operator by applying this equation to the up-in vacuum. This gives
\begin{equation}
    \epsilon^*_{\text{du}} \,
    b_{\alpha \text{d}}' \,
    | 0 \rangle =
    - \beta^*_{\text{ou}} \,
    a_{\alpha \text{o}}'^{\,\dagger} \,
    | 0 \rangle \, .
\end{equation}
This is then plugged into equation \eqref{eq:pairampl}, which after using the bosonic commutation relation simplifies as follows
\begin{equation}
    - \frac{\beta_{\text{ou}}^*}{\epsilon^*_{\text{du}}} \,
    \langle 0' | a_{\alpha \text{o}} \,
    a_{\alpha \text{o}}^{\dagger}
    | 0 \rangle =
    - \langle 0' | 0 \rangle \,
    \frac{\beta_\text{ou}^*}{\epsilon^*_\text{du}} \, ,
\end{equation}
Squaring this expression and comparing to equation \eqref{eq:pairprob} gives the relative probability
\begin{equation}\label{eq:w-beta}
    w_\alpha = \frac{|\beta_\text{ou}|^2}{|\epsilon_\text{du}|^2} \, .
\end{equation}

The sum over probabilities of all allowed processes that start from the vacuum has to equal to one. This can be thought of as a special case of the optical theorem or can simply be derived by inserting a complete set of down-out states into $\langle 0 | 0 \rangle = 1$. Thus we have
\begin{equation}\label{}
    C \,
    \left( 1 +
    \sum_{\alpha} w_\alpha +
    \sum_{\alpha \geq \beta} w_\alpha \, w_\beta +
    ... \right) =
    1 \, .
\end{equation}
where the first series consists of all processes where one pair is created, the second has two pairs, etc. Given that we know the relative probabilities, this can be used to determine the vacuum persistence. The sum over series in this equation evaluates to the following
\begin{equation}\label{}
    C \,
    \prod_{\alpha} \,
    \frac{1}{1 - w_{\alpha}} =
    1 \, ,
\end{equation}
Using equation \eqref{eq:w-beta} for the relative probability, we find the vacuum persistence in terms of the Bogoliubov coefficients
\begin{equation}\label{eq:C-beta}
    C =
    \prod_{\alpha} \,
    \left(1 -
    \frac{|\beta_\text{ou}|^2}
    {|\epsilon_\text{du}|^2} \right)
    \, ,
\end{equation}
This equation explicitly shows that the vacuum persistence is strictly less than one when $\beta_{i'i} \neq0 $, precisely because it decays due to pair creation.

The pair creation and vacuum persistence probabilities can further be expressed in terms of the reflection and transmission amplitudes. Equation \eqref{eq:Bogrt-K} gives the $\beta_{i'i}$ and $\epsilon_{i'i}$ coefficients in terms of the up amplitudes, but let us write everything in terms of the in amplitudes as is commonly done in the study of black hole radiation. To do so, we square the two lower Wronskian equations in \eqref{eq:Wron}, which gives
\begin{equation}\label{}
    |r_\text{u}|^2 =
    |r_\text{i}|^2 \, ,
    \qquad
    \frac{k}{|\omega_\text{e}|} \,
    \textcolor{black}{|t_\text{u}|^2 =
    \frac{|\omega_\text{e}|}{k} \,
    |t_\text{i}|^2 } \, .
\end{equation}
Using this in equation \eqref{eq:w-beta} gives for the relative probability
\begin{equation}\label{eq:w-rt}
    w_\alpha =
    \frac{|\omega_\text{e}|}{k} \,
    \frac{|t_\text{i}|^2}
    {|r_\text{i}|^2} \, .
\end{equation}
Similarly the vacuum persistence probability \eqref{eq:C-beta} can be written in terms of transmission amplitude as follows
\begin{equation}\label{eq:C-t}
    C =
    \prod_\alpha \frac{1}
    {1 + \frac{|\omega_\text{e}|}{k} \, |t_\text{i}|^2} \, ,
\end{equation}
where the reflection amplitude was eliminated using the upper two Wronskian equations in \eqref{eq:Wron}. These equations should not be misinterpreted as saying that pair creation happens whenever the transmission coefficient is non-zero. Instead, it requires the Bogoliubov coefficient to be non-zero, which only happens for frequencies in the superradiant interval, and for those frequencies, the probabilities are determined by the transmission coefficient.

\subsection{Vacuum decay rate}\label{ss:vacrate}

The pair creation and vacuum persistence probabilities can be used to derive other measures of pair creation that are more commonly used in the literature. Let us first introduce the vacuum decay rate $\Gamma$, which is defined in terms of the vacuum persistence as follows
\begin{equation}\label{eq:C-Gamma}
    C =
    |\langle 0' | 0 \rangle |^2 =
    e^{ - \Gamma \, t} \, .
\end{equation}
It can be computed using what we found for $C$ in equation \eqref{eq:C-t}. After taking the $\ln$ of \eqref{eq:C-Gamma} and expanding $\text{ln} \, C$ we find
\begin{equation}\label{eq:Gammastep}
    \Gamma \, t =
    \sum_{n=1}^{\infty} \frac{(-1)^{n+1}}{n}
    \sum_\alpha
    \left( \frac{|\omega_\text{e}|}{k} \,
    |t_\text{i}|^2 \right)^n \, .
\end{equation}
The standard prescription for converting the sum over frequencies into an integral is the following
\begin{equation}\label{eq:sumtoint}
    \sum_{\omega} \rightarrow
    \frac{t}{2 \pi} \int_{m}^{e \phi_\text{h}} d \omega \, .
\end{equation}
Applying this to \eqref{eq:Gammastep} results in the following equation for the vacuum decay rate in terms of the transmission amplitude
\begin{equation}\label{eq:Gamma-t}
    \Gamma
    = \frac{1}{2\pi}
    \sum_{n=1}^{\infty}
    \frac{(-1)^{n+1}}{n}
    \sum_{\ell,m_\ell} \,
    \int_{m}^{e \phi_\text{h}} d\omega \,
    \mathcal{T}^{n}
    \, .
\end{equation}

Equation \eqref{eq:Gamma-t} was first derived through this formalism by \cite{Nikishov:1970br}. The alternative and more common way of finding the vacuum decay rate is through the effective action formalism. The vacuum persistence amplitude can be written as follows
\begin{equation}\label{eq:C-W}
    \langle 0' | 0 \rangle =
    e^{i \, W} \, ,
\end{equation}
where $W$ is the effective action. Squaring and comparing to equation \eqref{eq:C-Gamma} gives the standard formula
\begin{equation}\label{eq:Gamma-W}
    \Gamma =
    \frac{2 \, \text{Im} \, W}
    {t} \, .
\end{equation}
Given that the action scales with time in a theory with time-translation symmetry, equation \eqref{eq:C-W} further shows why it is reasonable to expect that the vacuum persistence $C$ have the time dependence stated in equation \eqref{eq:C-Gamma}.

Before moving on, let us comment on how the effective action is computed in the references to which we will compare our results. The effective action is obtained by performing the path integral over the scalar field in the curved background of the black hole. Since the action of this theory is quadratic in the scalar, the path integral can be done and the answer can be written in terms of the trace of the fluctuation operator. For spacetimes that have sufficient symmetry, such as AdS$_2$, the eigenvalue problem of this operator can be solved and the trace can be exactly calculated \cite{Comtet:1984mm,Pioline:2005pf}. In more general spacetimes, such as Reissner--Nordström, the trace is written as a worldline path integral, which in the semi-classical approximation can be evaluated using one-loop instanton methods \cite{Brown:2024ajk}.

\subsection{Total emission rate}\label{ss:emrate}

The other commonly used measure of pair creation is the expected number of pairs created per unit time, or what is commonly called the emission rate. It can be found by summing over the probabilities of all possible pair creation processes from the vacuum weighted by the number of created pairs
\begin{equation}\label{eq:Ndef1}
    \langle N \rangle =
    C \left(
    \sum_{\alpha} w_\alpha +
    2 \sum_{\alpha \geq \beta} w_\alpha \, w_\beta +
    ...
    \right) \, .
\end{equation}
The sum over series in parentheses evaluated to the following
\begin{equation}\label{}
    \langle N \rangle =
    \sum_{\alpha} \frac{w_\alpha}{1 - w_\alpha} \, .
\end{equation}
Using the equation for the relative probability \eqref{eq:w-rt} in terms of the reflection and transmission amplitudes, the first two rows of the Wronskian relations \eqref{eq:Wron} between the amplitudes, and equation \eqref{eq:sumtoint} to convert the frequency sum to an integral, we find the following equation for the emission rate in terms of the transmission amplitude
\begin{equation}\label{eq:N-t}
    \frac{d \langle N \rangle}{dt}
    = \frac{1}{2\pi} \,
    \sum_{\ell,m_\ell} \,
    \int_{m}^{e \phi_\text{h}} d\omega \,
    \frac{|\omega_\text{e}|}{k} \, |t_\text{i}|^2 \, .
\end{equation}
This agrees with the zero temperature limit of Hawking's formula for charged particle production \cite{Hawking:1975vcx}.

An alternative derivation of the emission rate, which will also make it easier to generalize to non-zero temperature, is to write it as the expectation value of the total number operator for the out particles
\begin{equation}\label{eq:Ndef2}
   \langle N \rangle
    =
    \sum_{\alpha} \,
    n_\alpha
    \, ,
\end{equation}
where $n_\alpha$ are the average occupation numbers
\begin{equation}\label{}
    n_\alpha
    =
    \langle a'^{\, \dagger}_{\alpha \text{o}} \,
    a'_{\alpha \text{o}} \rangle_\text{vac}
    \, ,
\end{equation}
Equation \eqref{eq:aprima} can be used to write the out operator in terms of the up-in operators which gives
\begin{equation}\label{eq:nstep}
    n_\alpha =
    |\beta_{\text{ou}}|^2 \,
    \langle b'_{\alpha \text{u}} \,
    b'^{\, \dagger}_{\alpha \text{u}} \rangle_\text{vac} \, .
\end{equation}
After using the bosonic commutation relation and using equation \eqref{eq:Bogrt-K} to write the Bogoliubov coefficient in terms of the transmission amplitude, we find
\begin{equation}
    n_\alpha =
    \frac{|\omega_\text{e}|}{k} \,
    |t_\text{i}|^2 \, .
\end{equation}
After plugging into \eqref{eq:Ndef2} this agrees with equation \eqref{eq:N-t}.

Let us generalize this to finite temperature and derive Hawking's formula for the thermal emission rate. To do so, we will replace the up-in vacuum state with the Unruh state \cite{Unruh:1976db}, which amounts to replacing the up mode vacuum with a thermal density matrix, while leaving the in modes in their vacuum state.

For $\omega \geq e\phi_\text{h}$, the up modes have non-zero thermal occupation numbers given by the standard
\begin{equation}\label{eq:thermoccup-a}
    \langle \, a^{\, \dagger}_{\alpha \text{u}} \,
    a_{\alpha \text{u}} \, \rangle_\text{th} =
    \frac{1}{e^{\omega_\text{e}/T} - 1} \, .
\end{equation}
As a result, the out particles also obtain non-zero expectation values which we can find using the Bogoliubov equation \eqref{eq:aprima} with the non-zero coefficients now given by \eqref{eq:Bogrt-nK}. This results in
\begin{equation}
    n_\alpha =
    |\alpha_\text{ou}|^2 \,
    \langle \, a^{\, \dagger}_{\alpha \text{u}} \,
    a_{\alpha \text{u}} \, \rangle_\text{th} \, .
\end{equation}
Using equation \eqref{eq:thermoccup-a} and equation \eqref{eq:Bogrt-nK} to write the Bogoliubov coefficient in terms of the transmission amplitudes, we find
\begin{equation}
    n_\alpha =
    \frac{\omega_\text{e}}{k} \,
    \frac{|t_\text{i}|^2}
    {e^{\omega_e/T} - 1} \, ,
    \qquad
    \omega \geq e \phi_\text{h} \, .
\end{equation}

For $m \leq \omega \leq e\phi_\text{h}$, the anti-particle up modes have the following thermal occupation numbers
\begin{equation}\label{eq:thermoccup-b}
    \langle \, b^{\, \dagger}_{\alpha \text{u}} \,
    b_{\alpha \text{u}} \, \rangle_\text{th} =
    \frac{1}{e^{|\omega_\text{e}|/T} - 1} \, .
\end{equation}
We can use this to find the expectation of out particles. Starting from what we found in equation \eqref{eq:nstep}, which still applies because the other operators in the Bogoliubov equation \eqref{eq:aprima} go to zero due to the in modes still being in their vacuum state. After using the bosonic commutation relation and equation \eqref{eq:thermoccup-b}, we find
\begin{equation}
    n_\alpha =
    \frac{|\omega_\text{e}|}{k} \,
    |t_\text{i}|^2
    \left( 1 +
    \frac{1}{e^{|\omega_e|/T} - 1} \right) \, ,
\end{equation}
Using the fact that in this interval $|\omega_\text{e}| = - \omega_\text{e}$, this equation simplifies to
\begin{equation}
    n_\alpha =
    \frac{\omega_\text{e}}{k} \,
    \frac{|t_\text{i}|^2}
    {e^{\omega_e/T} - 1} \, ,
    \qquad
    m \leq \omega \leq e \phi_\text{h} \, .
\end{equation}
Putting together the contribution from these two intervals, we find the full thermal emission rate
\begin{equation}\label{eq:emHawk}
    \frac{d \langle N \rangle}{dt}
    = \frac{1}{2\pi} \,
    \sum_{\ell,m_\ell} \,
    \int_{m}^{\infty} d\omega \,
    \frac{\mathcal{T}}{e^{\omega_e/T}-1}
    \, .
\end{equation}

Having derived both the vacuum decay rate and the total thermal emission rate, let us comment on the relationship between the former \eqref{eq:Gamma-t}, which is usually computed at zero temperature, and the zero-temperature limit of the latter \eqref{eq:N-t}. First, equation \eqref{eq:Gamma-t} shows that the vacuum decay rate, which is usually computed from an effective action, can also be computed directly from a wave equation transmission coefficient (a greybody factor), just like we usually do for the emission rate. Furthermore, these two quantities are commonly used interchangeably in the literature. These equations show that they are not equal in general, but they also give us a criterion for when they are approximately equal, which is whenever the emission rate is sufficiently small, allowing us to ignore the higher $n$ terms in the vacuum decay rate. When the vacuum decay rate is found using the worldline instanton method, the sum over $n$ corresponds to a sum over instanton winding number. This method is only applicable in the semi-classical limit, which requires having the instanton action be large, which then results in the terms in the sum over $n$ being exponentially small. Therefore, whenever the vacuum decay rate is computed using the worldline instanton method, it is then also approximately equal to the emission rate, and both of them are exponentially small.

\section{Emission spectrum}\label{sec:spec}

The emission spectrum is determined by the transmission coefficient, which is found from the ratio of the amplitudes of the transmitted wave and the incident wave. Determining this ratio is an example of a differential equation connection problem. In \cite{Bonelli:2021uvf}, the connection problem was solved, and the resulting transmission coefficient was found for the confluent Heun equation  which our radial equation is an example of. It takes the following form
\begin{equation}\label{eq:Heuneq}
    \frac{d^2 \psi}{dz^2} +
    V_\text{Heun} \, \psi = 
    0 \, ,
\end{equation}
with a potential that has the following structure
\begin{equation}\label{eq:Heunpotgen}
    V_\text{Heun} = 
    \frac{1}{z^2(z-1)^2} \,
    \sum_{i=0}^{4} \, A_i \, z^i \, .
\end{equation}
Thus, it is a second order equation with two regular singular points at $0$ and $1$ and one irregular singular point at $\infty$. Their analysis uses the fact that solutions to differential equations can be written in terms of CFT$_2$ Virasoro conformal blocks and the fact that the analytical structure of these conformal blocks is known and comes from their connection with four-dimensional $N=2$ supersymmetric gauge theories. Here, we will only quote their formula for the transmission coefficient and leave the details of its derivation to the reference.

\subsection{Confluent Heun equation connection problem}\label{ss:Heun}

The Heun potential in equation \eqref{eq:Heuneq} is parameterized in \cite{Bonelli:2021uvf} as follows
\begin{equation}\label{eq:HeunpotCFT}
    V_\text{Heun} =
    - \frac{\frac{1}{4} - a_1^2 - a_2^2 + E}
    {z(z-1)} +
    \frac{\frac{1}{4} - a_1^2}{z^2} +
    \frac{\frac{1}{4} - a_2^2}{(z-1)^2}
    - \frac{m_3 \Lambda}{z}
    - \frac{\Lambda^2}{4} \, .
\end{equation}
The origin of this equation and the CFT$_2$ and the gauge theory meaning of these parameters can be found in the reference. The connection problem of this equation is then solved and the transmission coefficient is derived. It can be found in equations 71 and 72 of \cite{Bonelli:2021uvf}. Here we copy the main formula which reads
\begin{equation}\label{eq:Tgen}
    \mathcal{T} =
    - 2 \, \text{Im} \, a_2 \,
    \left|
    \sum_{\pm a} \,
    \frac
    {\Gamma(1+2a) \,
    \Gamma(2a) \,
    \Gamma(1 + 2 a_2) \,
    \Lambda^{-a+m_3} \,
    e^{\Lambda/2}}
    {\Gamma(\frac{1}{2} + a + m_3) \,
    \prod_{\pm a_1} \,
    \Gamma(\frac{1}{2} + a + a_1 + a_2)} \,
    \text{exp} \!
    \left(
    \tfrac
    {\partial \mathcal{F}^\text{inst}}
    {\partial a_1}
    \right) \!
    \bigg|_{\genfrac{}{}{0pt}{}{a_1 = + a}{a_2 = - a}}
    \right|^{-2}
    \, .
\end{equation}
Note that the sum consists of two terms with opposite signs of $a$ and in each term the product consists of two terms with opposite signs of $a_1$. Furthermore, note that this equation does not involve the $E$ parameter explicitly, but another two parameters $\mathcal{F}^
\text{inst}$ and $a$, which will be given shortly.

The radial equation can be mapped onto the same confluent Heun equation using the following transformation
\begin{equation}\label{}
    z = \frac{r-r_-}{r_+-r_-} \, ,
    \qquad
    \psi = r \, f^{\frac{1}{2}} \, R \, .
\end{equation}
This results in a Heun potential that has the structure of \eqref{eq:Heunpotgen} with the coefficients $A_i$ given in terms of the black hole and radiation parameters as follows
\begin{equation}\label{eq:Heunparam}
    \begin{split}
        A_0 & =
        \tfrac{1}{4} -
        \frac{r_-^2(r_-\omega-eQ)^2}{(r_+-r_-)^2} \, ,
        \\
        A_1 & =
        \frac
        {2 r_- (r_- \omega - eQ) (2 r_- \omega - eQ)}
        {(r_+-r_-)}
        + r_-^2 m^2
        + l(l+1) \, ,
        \\
        A_2 & =
        e^2 Q^2
        - r_- (3 r_- - 2 r_+) m^2
        - l(l+1)
        + 6 r_- \omega (r_- \omega - e Q) \, ,
        \\
        A_3 & =
        \left(
        - 4 r_- \omega^2
        + 2 eQ \omega
        + (3 r_- - r_+ ) m^2
        \right) \,
        (r_+ - r_-) \, ,
        \\
        A_4 & =
        (\omega^2 - m^2) \,
        (r_+ - r_-)^2 \, .
    \end{split}
\end{equation}
To use the transmission coefficient \eqref{eq:Tgen}, we need to determine the parameters in that equation in terms of the black hole parameters, which is done by comparing equations \eqref{eq:HeunpotCFT} and \eqref{eq:Heunparam}. This results in\footnote{
Note that there are eight different mappings between these parameters, corresponding to picking a sign for $a_1$, $a_2$ and for $m_3$ and $\Lambda$ such that they have the same sign. The transmission coefficient is independent of this choice. We will take $(+,+,+)$.
}
\begin{equation}\label{eq:CFTparam1}
    \begin{split}
        E & =
        - e^2 Q^2
        + m^2 r_+^2
        + \tfrac{1}{4} + l(l+1)
        \\
        & \quad \,
        - \omega^2 (3 r_+^2 + 2 r_+ r_- + r_-^2)
        + 2 eQ \omega (2 r_+ + r_-) \, ,
        \\
        a_1 & =
        i \frac
        {r_- (eQ - r_- \omega)}
        {r_+-r_-} \, ,
        \\
        a_2 & =
        i \frac
        {r_+ (eQ - r_+ \omega)}
        {r_+-r_-} \, ,
        \\
        m_3 & =
        i \frac
        {- 2 M \omega^2 + e Q \omega + M m^2}
        {\sqrt{\omega^2 - m^2}} \, ,
        \\
        \Lambda & =
        - 2 i \sqrt{\omega^2 - m^2} \, (r_+-r_-) \, .
    \end{split}
\end{equation}
Furthermore, an alternative set of parameters that we will find convenient is given by
\begin{equation}\label{eq:CFTparam2}
    \begin{split}
        m_1 & =
        a_1 + a_2 =
        - i \left( \frac{\omega_\text{e}}{2 \pi T} -
        2 M \omega + eQ \right) \, ,
        \\
        m_2 & =
        a_2 - a_1 =
        - i \left( 2 M \omega -
        e Q \right) \, .
    \end{split}
\end{equation}

The remaining parameters $\mathcal{F}^\text{inst}$ and $a$ from equation \eqref{eq:Tgen} are given in \cite{Bonelli:2021uvf} as an expansion in $\Lambda$. From equation \eqref{eq:CFTparam1} we can see that this requires a low temperature, i.e. a near-extremal black hole. Before moving on, let us first find the near-extremal $Q \, T \ll 1$ expansion of the other parameters in \eqref{eq:CFTparam1}, which we will also need. Using equations \eqref{eq:nearextexp}, we find\footnote{
We will not expand in $Q T \ll 1$ the $e \phi_\text{h}$ in the fraction $\frac{\omega_\text{e}}{T} = \frac{\omega - e \phi_\text{h}}{T}$, because this same fraction appears in the statistical factor in Hawking's formula \eqref{eq:emHawk}. This will give a cleaner final result. Furthermore, we have kept the next-to-leading-order term in $a_1$, because the transmission coefficient \eqref{eq:Tgen} involves $a_2 - a_2$, and the leading order terms cancel. As a result, we end up with a subleading term in $m_1$ and a non-zero $m_2$.
}
\begin{equation}\label{eq:CFTparam3}
    \begin{split}
        E & =
        \tfrac{1}{4} \!+\! \ell (\ell \!+\! 1) \!+\!
        m^2 Q^2 \!-\!
        e^2 Q^2
        \!-\! 6 Q^2 \omega (\omega \!-\! e)
        \, ,
        \\
        a_1 & =
        - i \frac{\omega_\text{e}}{4 \pi T} +
        i Q \left( 2 \omega -
        e \right)
        \\
        a_2 & =
        - i \frac{\omega_\text{e}}{4 \pi T} \, ,
        \\
        m_1 & =
        - i \frac{\omega_\text{e}}{2 \pi T} +
        i Q \left( 2 \omega -
        e \right)
        \\
        m_2 & =
        - i Q \left( 2 \omega -
        e \right) 
        \\
        m_3 & =
        - i Q \frac
        {2 \omega^2 - e \omega - m^2}
        {\sqrt{\scriptstyle \omega^2 - m^2}} \, ,
        \\
        \Lambda & =
        - 8 \pi i Q^2
        \sqrt{\scriptstyle \omega^2 - m^2} \, T \, .
    \end{split}
\end{equation}
The $\Lambda$ expansion of the $\mathcal{F}^\text{inst}$ parameter can be found in equation (175) of \cite{Bonelli:2021uvf} and is given by
\begin{equation}\label{eq:F-Lambda}
    \mathcal{F}^\text{inst} =
    - \frac
    {\frac{1}{4} - a^2 - a_2^2 + a_1^2}
    {\frac{1}{2} - 2 a^2} \,
    m_3 \, \Lambda
    + \mathcal{O}(\Lambda^2)
    \, .
\end{equation}
The $\mathcal{F}^{inst}$ parameter is related to $a$ and $E$
through the Matone relation, which is given by
\begin{equation}\label{}
    E =
    a^2 - \Lambda \, \partial_\Lambda \, 
    \mathcal{F}^\text{inst} \, .
\end{equation}
Inverting this equation using \eqref{eq:F-Lambda}, the following $\Lambda$ expansion for $a$ is found
\begin{equation}\label{eq:a-Lambda}
    a =
    \sqrt{E} -
    \frac
    {\frac{1}{4} - E + a_1^2 - a_2^2}
    {\sqrt{E} \, (1 - 4 E)} \,
    m_3 \, \Lambda +
    \mathcal{O}(\Lambda^2) \, .
\end{equation}
Note that this expansion in $\Lambda$ does not correspond to an expansion in $Q T$ term by term, since a part of the  $T$-dependence in $a_1^2+a_2^2$ and the $ T $ in $\Lambda$ cancel. This results in the correction that is sub-leading in $\Lambda$ giving a term that contributes to $a$ at leading order in the temperature
\begin{equation}\label{eq:a-T}
    a =
    \sqrt{E} -
    4 Q^4
    \frac
    {(2 \omega^2 - e \omega - m^2) \,
    (2 \omega - e)}
    {\sqrt{E} \, (1 - 4 E)} \,
    \omega_\text{e}
    + \mathcal{O}(Q \, T) \, .
\end{equation}
This shows that the $\Lambda$ correction in \eqref{eq:a-Lambda} can only be ignored if both $Q T \ll 1 $ and $ Q \, |\omega_\text{e}| \ll 1$. Thus, equation \eqref{eq:a-T} should be understood as an expansion in both of these parameters, i.e. it only holds for frequencies close to the superradiant threshold $e \phi_\text{h}$. For consistency, let us also expand $E$ in $Q \, \omega_\text{e}$ to obtain the correct linear in $Q \, \omega_\text{e}$ term in this expansion. The following is found
\begin{equation}\label{eq:a-Tomegae}
    a =
    i \sqrt{\scriptstyle Q^2 e^2 -
    Q^2 m^2 -
    \frac{1}{4} - \ell(\ell + 1)}
    + i
    \frac{\textcolor{black}{2} Q^2 e}
    {\sqrt{\scriptstyle Q^2 e^2 -
    Q^2 m^2 -
    \frac{1}{4} - \ell(\ell + 1)}} \,
    \omega_\text{e} +
    \mathcal{O} \left( Q \, T, \,
    (Q \, \omega_\text{e} )^2 \right) \, .
\end{equation}
Without checking, it is not clear whether terms that are higher order in $\Lambda$ would give further correction to the leading order in $ Q T$ term, or whether those corrections would further correct the linear in $Q \, \omega_\text{e}$ term. We will see in subsection \ref{ss:extend} that equation \eqref{eq:a-Tomegae} is correct at this order. We will also see in subsection \ref{ss:Gamma-sp} that this linear correction will be crucial for determining the total emission rate.

With this, all the parameters in the transmission coefficient \eqref{eq:Tgen} have been determined for a near-extremal black hole and for frequencies around the superradiant threshold.

\subsection{Spectrum at large charge around the threshold frequency}\label{ss:largeQ}

Let us find the transmission coefficient and the resulting spectral emission rate in the large black hole limit, where equation \eqref{eq:Tgen} significantly simplifies.  Note that all the parameters in equation \eqref{eq:CFTparam3} scale with $eQ$. Thus, we define this limit, which we will also refer to as the large charge limit as
\begin{equation}
    e Q \gg 1 \, .
\end{equation}
Furthermore, when the mass of the scalar particle is very small $\frac{m}{e} \ll 1$, we will find that another relevant scale appears in the problem, which is 
\begin{equation}\label{eq:Qstar}
    e Q_* =
    \frac{e}
    {(e \! - \! \sqrt{ \scriptstyle e^2 - m^2} \, )} \approx
    \frac{2 e^2}{ m^2} \gg 1 \, .
\end{equation}
We will see that it will matter when computing the total rates in Section \ref{sec:total} whether we have a large $1 \ll eQ \ll eQ_*$ or a very large black hole $e Q_* \ll e Q$.

For the remainder of this section, we will use the $m_2$ parameter instead of $a_1$ in equation \eqref{eq:Tgen}. Note that all parameters in equation \eqref{eq:CFTparam3} except for $E$ are purely imaginary. Around the superradiant threshold, the imaginary part of $m_2$ and $m_3$ is negative, while that of $a$ is positive
\begin{equation}\label{eq:Im-mod}
    \begin{split}
        m_2 & = i \, \text{Im} (m_2) = - |m_2| \, ,
        \\
        m_3 & = i \, \text{Im} (m_3) = - |m_3| \, ,
        \\
        a & = i \, \text{Im} (a) = + |a| \, .
    \end{split}
\end{equation}
Furthermore, by absolute value, these parameters compare as follows
\begin{equation}\label{eq:paramord}
    0 <
    |m_3| \leq
    |a| <
    |m_2| \, .
\end{equation}
At the superradiant threshold frequency we have 
\begin{equation}\label{eq:paramdiff}
    |m_2| - |a| =
    \frac{Q}{Q_*} \, ,
    \qquad
    |a| - |m3| = 0 \, .
\end{equation}
Therefore, even though each of these parameters is large when $eQ \gg 1$, their differences need not necessarily be.

To take the limit of transmission coefficient, let us first show that the $-$ term in the denominator sum in \eqref{eq:Tgen} dominates the $+$ term at large charge. To do so, let us determine the ratio of the modulus (squared) of the $+$ term to the $-$ term. In the $e Q \gg 1 $ limit, using \eqref{eq:paramord} we find
\begin{equation}\label{eq:termratio}
    \left| \frac
    {\Gamma(\frac{1}{2} - i|a| - i|m_3|) \,
    \Gamma(\frac{1}{2} - i|a| + 2 a_2 + i|m_2|) \,
    \Gamma(\frac{1}{2} - i|a| - i|m_2|) \,
    (-i)^{-i|a|}}
    { \Gamma(\frac{1}{2} + i|a| - i|m_3|) \,
    \Gamma(\frac{1}{2} + i|a| + 2 a_2 + i|m_2|) \,
    \Gamma(\frac{1}{2} + i|a| - i|m_2|) \,
    (-i)^{+i|a|}} \right|^2 =
    e^{- \pi \, ( |m_3| + 3 |a| )} \, .
\end{equation}
This shows that the $+$ term is exponentially suppressed relative to the $-$ term. In writing the left hand side of this equation, we used the fact that $m_2 = - i |m_2|$, $m_3 = - i |m_3|$ and $a = - i |a|$. We also used the fact that the exponential with $\partial_{a_1} \mathcal{F}^\text{inst}$ in equation \eqref{eq:Tgen} is a pure phase, since $\mathcal{F}^\text{inst}$ is real and $\partial_{a_1}$ is imaginary. To obtain the result in \eqref{eq:termratio}, we use Stirling's approximation. We only approximated those $\Gamma$ functions that have a large argument, i.e. those that do not involve the differences from \eqref{eq:paramdiff}. The remaining $\Gamma$ functions can be treated as being order one numbers. One can check that if we had further taken $e Q \gg eQ_*$, we would approximate an additional $\Gamma$ function which would still gives an exponentially small ratio. Therefore, the same conclusion holds for any $eQ \gg 1$.

The transmission coefficient, after dropping the $+$ term in \eqref{eq:Tgen} reduces to the following
\begin{equation}\label{}
    \mathcal{T} \!=\!
    - 2 \text{Im} a_2 
    \left|
    \frac
    {\Gamma(\tfrac{1}{2} \!-\! i |a| \!-\! i |m_3|) \,
    \Gamma(\tfrac{1}{2} \!-\! i |a| \!+\! 2 a_2 \!+\! i |m_2|) \,
    \Gamma(\tfrac{1}{2} \!-\! i |a| \!-\! i |m_2|)}
    {\Gamma(1 - 2 i |a|) \,
    \Gamma(- 2 i |a|) \,
    \Gamma(1 + 2 a_2)}
    \right|^{2}
    \! e^{\pi (|m_3| - |a|)}
    \, .
\end{equation}
Let us now take the large charge limit of this equation. We will not expand the $\Gamma$-functions with $a_2$ as we do not want to assume anything about the size of $\frac{\omega_\text{e}}{T}$ relative to the other parameters. Notice that the remaining $\Gamma$-functions do not depend on the differences between the parameters, so they each have a large argument when $eQ \gg 1$ a Stirling's approximation can be used. Taking this limit results in
\begin{equation}\label{}
    \mathcal{T} =
    -
    \frac{
    \sinh 2 \pi \, \text{Im} \, a_2 }{
    \cosh \pi \left(
    |m_2| - |a| + 2 \, \text{Im} \, a_2
    \right) } \,
    e^{\pi ( |a| - |m_2| )} \, .
\end{equation}
Using the equation for $a_2$ in terms of the black hole parameters \eqref{eq:CFTparam3}, this can be further simplified\footnote{
We also rewrite the absolute values in terms of the imaginary part using \eqref{eq:Im-mod}. In the next subsection, we will extend this equation beyond the small interval around the superradiant frequencies, where the sign of the imaginary part of each of these parameters can change, and therefore it cannot be written in terms of the absolute values across the entire frequency range.
}.
Our final equation for the near-extremal transmission coefficient of the $(\omega, \ell, m_\ell)$ mode at large charge is given by
\begin{equation}\label{eq:Tfin}
    \mathcal{T} =
    \frac
    {e^{\omega_\text{e}/T} -
    1}
    {e^{\omega_\text{e}/T} +
    e^{- 2 \pi (\text{Im} \, m_2 + \text{Im} \, a)}} \, .
\end{equation}
Using Hawking's formula \eqref{eq:emHawk}, from this transmission coefficient we find the following emission spectrum
\begin{equation}\label{eq:spectfin}
    \frac{d^2 \langle N_\ell \rangle}{d\omega \, dt}
    =
    \frac{1}{2 \pi} \,
    \frac{
    1 }{
    e^{\omega_\text{e}/T} +
    e^{- 2 \pi (\text{Im} \, m_2 + \text{Im} \, a )} } \, .
\end{equation}
The parameters $m_2$ and $a$ can be found in equations \eqref{eq:CFTparam3} and \eqref{eq:a-Tomegae}. These two equations apply in the interval where WKB theory will fail, but they also only apply in a small interval around the superradiant threshold, due to the fact that the $a$ parameter is only known as an expansion in $Q |\omega_\text{e}|$. The complete equation for $a$ will be found in the next subsection.

Equations \eqref{eq:Tfin} and \eqref{eq:spectfin} have the required properties discussed in the introduction. Equation \eqref{eq:Tfin} smoothly goes through $0$ at the superradiant bound $\omega=e \phi_\text{h}$ and equation \eqref{eq:spectfin} does not blow up. Instead, it has a finite value at $\omega = e \phi_\text{h}$, which at large charge takes the following value
\begin{equation}\label{eq:spectmax}
    \frac
    {d^2 \langle N_\ell \rangle}
    {d\omega \, dt} \Bigg|_\text{max} =
    \frac{1}{2 \pi} \,
    e^{- 2 \pi Q ( \,e - \sqrt{e^2 - m^2} \, )} \, .
\end{equation}
If we take the additional limit of not being too close to the superradiant threshold $\omega=e \phi_\text{h}$, then $\frac{\omega_\text{e}}{T}$ is not too large and the transmission coefficient simplifies to the following, which takes the same form as the WKB result that we will derive in the next subsection
\begin{equation}\label{eq:TWKB}
    \mathcal{T}
    =
    \begin{cases}
        + \, 1 \, , &
        \omega > e \phi_\text{h}
        \\
        - \, e^{+ 2 \pi
        (\text{Im} \, m_2 + \text{Im} \, a)} \, , &
        \omega < e \phi_\text{h} \, .
    \end{cases}
\end{equation}
Similarly, for the spectral rate we find
\begin{equation}\label{eq:spectWKB}
    \frac{d^2 \langle N_\ell \rangle}{d\omega \, dt}
    =
    \frac{1}{2 \pi} \,
    \begin{cases}
        0 \, , &
        \omega > e \phi_\text{h}
        \\
        e^{+2\pi
        (\text{Im} \, m_2 + \text{Im} \, a) } \, , &
        \omega < e \phi_\text{h} \, .
    \end{cases}
\end{equation}
By inspecting these equations, we can notice that the interval where the exact result differs from the WKB result shrinks with temperature. This can also be seen in figures \ref{fig:trans} and \ref{fig:spect}. Therefore, we can also think of these two equations as the $T=0$ limit of equations \eqref{eq:Tfin} and \eqref{eq:spectfin}.

\subsection{Extending the spectrum to all frequencies}\label{ss:extend}

Equations \eqref{eq:Tfin} and \eqref{eq:spectfin} apply only across a range of frequencies around the superradiant bound. This comes from the fact that $a$ is only known as an expansion around this $e\phi_\text{h}$ \eqref{eq:a-Tomegae}. Let us extend this to the full frequency range by comparing the transmission coefficient we found to the one obtained from WKB theory, which applies everywhere but a small interval around $e\phi_\text{h}$.

WKB theory can be used when the effective potential scales with a large parameter, which in our case is true when $eQ \gg 1$. When $\omega \leq e \phi_\text{h}$, the effective potential develops a barrier, and the transmission coefficient for tunneling under the barrier is given by the following equation \cite{landau1977quantum}
\begin{equation}\label{eq:TfromWKB}
    \mathcal{T} = e^{- \, 2 \, I_\text{WKB}} \, .
\end{equation}
This requires us to compute the following integral
\begin{equation}\label{eq:WKBint1}
    I_\text{WKB} =
    \int_{r_{*,1}}^{r_{*,2}} dr_*
    \sqrt{-V_\text{eff}(r_*)}
    =
    \int_{r_{1}}^{r_{2}} \frac{dr}{f(r)}
    \sqrt{-V_\text{eff}(r)}
    \, ,
\end{equation}
where $ r_{*, 1, 2}$ are the turning points of this potential $V( r_{*, 1, 2})=0$ that define the classically-forbidden region, i.e. the interval where the potential is negative. For a large black hole, the last term in the effective potential \eqref{eq:Veff} is small compared to the others and can be ignored, which results in the following
\begin{equation}
    V_\text{eff} \approx
    \left( \omega  - e \phi \right)^2 -
    f \left( m^2 +
    \frac{\ell(\ell+1)}{r^2}
    \right) \, .
\end{equation}
When $\omega \leq e \phi_\text{h}$, there is no barrier and WKB theory predicts that the transmission coefficient is exponentially close to one.

We should also note that the exact condition that WKB theory be applicable is that the potential varies slowly over its local wavelength $\frac{|d V / dr_*|}{|V|^{\frac{3}{2}}} \ll 1$. Near the horizon, this implies $\frac{T}{|\omega_\text{e}|} \ll 1$, i.e., $ |\omega_\text{e}| \gg T$. This gives the statements that were made earlier, that WKB theory fails in a small interval of frequencies around the superradiant threshold and that that interval is proportional to the temperature of the black hole.

Let us rewrite this problem in terms of the parameters that appear in the Heun potential \eqref{eq:HeunpotCFT}. At large charge, the $\tfrac{1}{4}$ terms in the Heun potential \eqref{eq:HeunpotCFT} can be ignored, which gives us
\begin{equation}\label{}
    V_\text{Heun}(z) \approx
    \frac{a_1^2 + a_2^2 - E}
    {z(z-1)}
    - \frac{a_1^2}{z^2}
    - \frac{a_2^2}{(z-1)^2}
    - \frac{m_3 \Lambda}{z}
    - \frac{\Lambda^2}{4} \, .
\end{equation}
Instead of writing the black hole parameters in terms of the CFT parameters by inverting equation \eqref{eq:CFTparam1}, note that the effective potential and the Heun potential are related as follows when $eQ \gg1 $
\begin{equation}
    \frac{\sqrt{-V_\text{eff}}}{f} \approx
    \frac{\sqrt{-V_\text{Heun}}}{r_+ - r_-} \, .
\end{equation}
As a result, we can directly write the WKB integral in terms of the CFT potential as follows
\begin{equation}\label{eq:WKBint2}
    I_\text{WKB} =
    \int_{z_{1}}^{z_{2}} dz \,
    \sqrt{-V_\text{Heun}(z)}
    \, .
\end{equation}

Let us discuss the complex $z$-plane analytic structure of the integrand in \eqref{eq:WKBint2} for $\omega \leq e \phi_\text{h}$ before doing the integral. Consider the following function
\begin{equation}\label{eq:f(z)}
    f(z) = \sqrt{-V_\text{Heun}(z)} \, .
\end{equation}
The effective potential can be written in terms of its zeros as follows
\begin{equation}
    V_\text{Heun}(z) =
    \frac
    {(z - z^{(\ell)}_3) \,
    (z - z^{(\ell)}_4) \,
    (z - z_1) \,
    (z - z_2)}
    {z^2 \,
    (z-1)^2} \, .
\end{equation}
Here, $z_{1,2}$ are the turning points and are both greater than $z=1$ ($r = r_+$). $z^{(\ell)}_{3,4}$ are less than $z = - \frac{r_-}{r_+-r_-}$ ($r=0$) and both approach this value as $\ell$ is taken to be small. Therefore, the zeros are ordered as follows
\begin{equation}
    z^{\ell}_3 < z^{\ell}_4 < 0 < 1 < z_1 < z_2 \, .
\end{equation}
As a result, the function $f(z)$ has two branch cuts, one between $z_{1,2}$ and one between $z^{\ell}_{3,4}$, in addition to the poles at $0, 1, \infty$. Let us consider the contour integrals around the poles and branch cuts. The residues at the poles are found to be (using $m_2$ instead of $a_1$)
\begin{equation}
    \begin{split}
        \text{Res}(0) & =
        + a_2 - m_2 \, ,
        \\
        \text{Res}(1) & =
        - a_2 \, ,
        \\
        \text{Res}(\infty) & =
        + m_3 \, .
    \end{split}
\end{equation}
The contour integrals around the branch cuts can be written in terms of real integrals between the zeros defining the branch. For the contour around the turning points $\gamma_{12}$, the integral can be related to the WKB integral \eqref{eq:WKBint2} as follows
\begin{equation}
    \oint_{\gamma_z} f =
    - 2 \int_{z_1}^{z_2} dz \,
    \sqrt{-V_\text{Heun}} =
    - 2 I_\text{WKB} \, ,
\end{equation}
and for the contour around the remaining two zeros $\gamma_{34}$, we have the following.
\begin{equation}
    \oint_{\gamma_{34}} f =
    + 2 \int_{z^{(\ell)}_{3}}^{z^{(\ell)}_{4}} dz \,
    \sqrt{-V_\text{Heun}} \, .
\end{equation}
When $\frac{\ell(\ell+1)}{eQ} \ll 1$, the latter can be performed in terms of elementary functions. Although $\ell$ can be arbitrarily large, we will find that all relevant modes required for computing the total emission rates in Section \ref{sec:total} will satisfy this approximation. The following is found for this integral
\begin{equation}\label{eq:ellWKBint}
    \oint_{\gamma_{34}} f =
    \frac{\pi \ell (\ell + 1)}
    {Q \sqrt{\scriptstyle e^2 - m^2}} \, .
\end{equation}
The contour integrals over the poles and branch cuts are related through the residue theorem as follows
\begin{equation}
    \text{Res}(0) +
    \text{Res}(1) +
    \text{Res}(\infty) +
    \frac{1}{2 \pi i} \, \oint_{\gamma_{12}} f +
    \frac{1}{2 \pi i} \oint_{\gamma_{34}} f =
    0 \, .
\end{equation}

The WKB integral can be found using the residue theorem in terms of the other contour integrals as follows
\begin{equation}
    2 I_\text{WKB} =
    2 \pi \left(
    \frac{\ell (\ell + 1)}
    {2 Q \sqrt{\scriptstyle e^2 - m^2}} -
    \text{Im} \, m_2 + 
    \text{Im} \, m_3
    \right)
    \, .
\end{equation}
Plugging into the WKB equation for the transmission coefficient \eqref{eq:TfromWKB}, we find
\begin{equation}\label{eq:TWKBfull}
    \mathcal{T}
    =
    \begin{cases}
        + \, 1 \, , &
        \omega > e \phi_\text{h}
        \\
        - \, e^{+ 2 \pi
        \left(
        \text{Im} \, m_2 -
        \text{Im} \, m_3 -
        \frac{\ell (\ell + 1)}{2 Q \sqrt{e^2 - m^2}}
        \right)} \, , &
        \omega < e \phi_\text{h} \, .
    \end{cases}
\end{equation}
As we said, this equation applies everywhere outside of a small interval around $e\phi_\text{h}$ given by $Q |\omega_\text{e}| \gg Q T$. The transmission coefficient found in the previous subsection \eqref{eq:TWKB} applies within the small interval $Q |\omega_\text{e}| \ll 1$. These two equations have the same form, thus we can compare them in their region of overlap. This results in the following function for the parameter $a$ which is applies across the full frequency range
\begin{equation}\label{eq:a-m3}
    a =
    -
    m_3
    -
    i \, \frac{\ell (\ell + 1)}{2 Q \sqrt{\scriptstyle e^2 - m^2}} \, .
\end{equation}
As a consistency check, when we expand this equation to linear order in $Q \omega_\text{e}$ and we take the $e Q \gg 1$ limit of the previous equation for $a$ \eqref{eq:a-Tomegae}, we find that they agree. This also implies that in the equation for $a$ expanded in $\Lambda$ \eqref{eq:a-Lambda}, the terms that are higher order in $\Lambda$ do not contain any extra corrections that are linear in $Q \omega_\text{e}$.

The transmission coefficient and the spectral emission rate are therefore given over the entire frequency interval by equations \eqref{eq:Tfin} and \eqref{eq:spectfin} from the previous subsection with the parameter $m_2$ given by \eqref{eq:CFTparam3} and $a$ given by the full \eqref{eq:a-m3}.

\subsection{Plots of the spectrum}\label{ss:plots}

Let us plot the transmission coefficient and the resulting spectrum found in equations \eqref{eq:Tfin} and \eqref{eq:spectfin}. Given that these two quantities are unitless, we can rewrite them in terms of unitless combinations of the physical parameters $eQ \, , \sqrt{G} QT \, , \frac{G m^2}{e^2}$, where we reintroduced $G$. Furthermore, we will plot these as a function of the frequency in units of the superradiant threshold $x = \frac{\omega}{e \phi_\text{h}} \approx \sqrt{G} \frac{\omega}{ e}$. Therefore, the functions $m_2$ \eqref{eq:CFTparam3} and $a$ \eqref{eq:a-m3} can be rewritten as follows.
\begin{equation}
    \begin{split}
        \omega_\text{e} & = eQ \, \frac{x-1}{QT} \, ,
        \\
        \text{Im} \, m_2 & =
        - eQ \, (2 x - 1 ) \, ,
        \\
        \text{Im} \, a & =
        e Q \,
        \frac
        {2 x^2 - x - \frac{m^2}{e^2}}
        {\sqrt{\scriptstyle x^2 - \frac{m^2}{e^2}}}
        \, .
    \end{split}
\end{equation}

\begin{figure}[H]
  \centering
  \hspace*{-0.3cm}
  \begin{subfigure}[b]{0.48\textwidth}
    \centering
    \begin{overpic}[width=\textwidth]{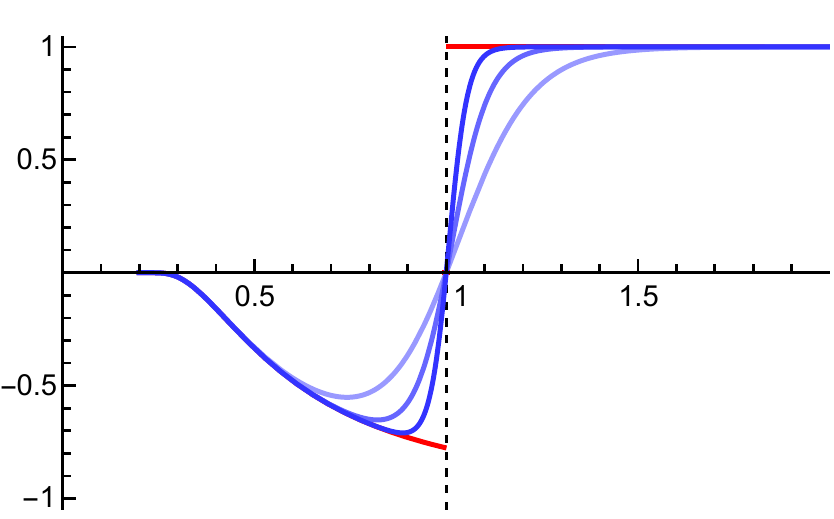}
    \put(96.5,32){$x$}
    \put(11,55){$\mathcal{T}$}
    \put(54.8,7.2){\textcolor{red}{$
    - e^{- 2 \pi Q
    ( e - \sqrt{\scriptstyle e^2 -m^2} \, ) }
    $}}
    \end{overpic}
    \caption{Black hole charge and particle mass are set to $eQ=2$ and $\frac{m}{e}=0.2$. The temperature is varied from $QT = 0.100$ to $QT=0.025$ (blue lines), with the latter being nearest to the WKB result (red line).}
    \label{fig:trans-L}
  \end{subfigure}
  \hfill
  %
  \begin{subfigure}[b]{0.48\textwidth}
    \centering
    \begin{overpic}[width=\textwidth]{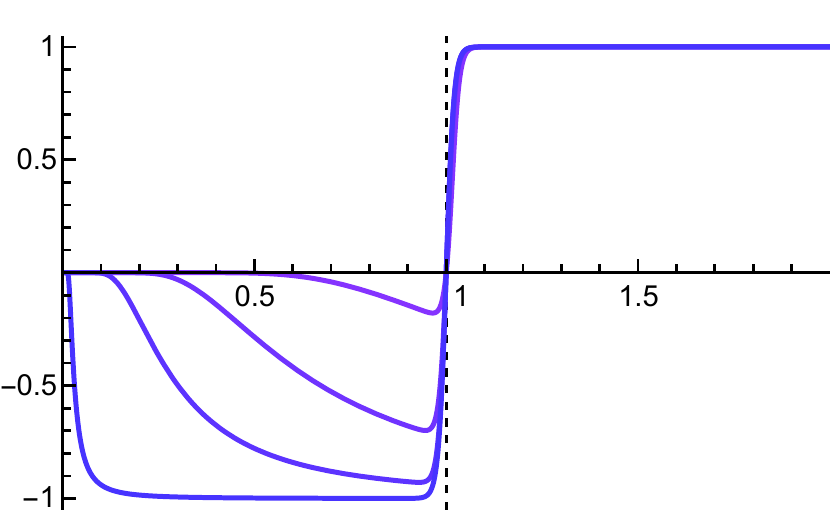}
    \put(96.5,32){$x$}
    \put(11,55){$\mathcal{T}$}
    \end{overpic}
    \caption{Black hole temperature and particle mass are set to $\frac{QT}{eQ} = 0.01$ and $\frac{m}{e} = 0.01$, which gives $Q_* / 2 \pi \approx 3000$. The charge is varied from $2$ to $5000$, with the latter being the most suppressed.}
    \label{fig:trans-R}
  \end{subfigure}
  \caption{The charged particle transmission coefficient for a large charged near-extremal black hole in units of the superradiant threshold frequency.}
  \label{fig:trans}
\end{figure}

Starting with the transmission coefficient, let us first see how the full equations compare to the WKB equations. In the left panel of figure \ref{fig:trans}, we plot \eqref{eq:Tfin} (blue lines) at fixed black hole size and particle mass but varying temperature. We also plot the WKB result \eqref{eq:TWKB} (red line). This plot shows that the WKB result does a good job of approximating the true transmission coefficient up to a small interval around the superradiant threshold frequency ($x=1$). Furthermore, we see that lowering the temperature decreases the size of this interval, which also shows that the WKB result can be thought of as a zero-temperature limit.

Note that the overall size of each graph is fixed by the WKB maximum, which is given by
\begin{equation}\label{eq:graphsize}
    e^{- 2 \pi \, \frac{Q \, }{Q_*}} \, ,
\end{equation}
where the scale $Q_*$ was defined in \eqref{eq:Qstar}. In the left panel of \ref{fig:trans}, the black hole size and particle mass were taken such that the ratio in \eqref{eq:graphsize} is of the order of one. Let us now see how the shape of the graph changes as we vary this ratio at a fixed temperature. At any particle mass $\frac{m}{e}$, we can take $Q \gg Q_*$. To unlock the opposite regime, we must set the particle mass to a small value, which makes $Q_*$ large and allows for $ 1 \ll e Q \ll e Q_*$.

On the right panel of \ref{fig:trans}, we plot the transmission coefficient at fixed black hole temperature and small particle mass and vary the black hole size. This plot shows that at $Q \ll Q_*$, there is no suppression in the transmission coefficient and it is approximately equal to one. In the opposite regime $Q \gg Q_*$, the exponential suppression kicks in.

\

\begin{figure}[H]
  \centering
  \hspace*{-0.1cm}
  \begin{subfigure}[b]{0.48\textwidth}
    \centering
    \begin{overpic}[width=\textwidth]{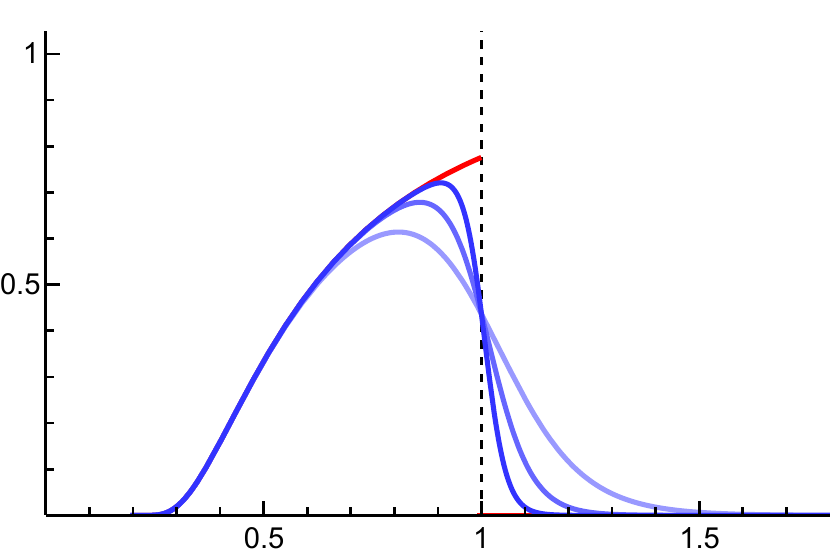}
    \put(96,7.5){$x$}
    \put(9,59){$
    2 \pi \,
    \frac{d^2 \langle N_\ell \rangle}{d \omega \, dt}
    $}
    \put(59.5,47.2){\textcolor{red}{$
    e^{- 2 \pi Q
    ( e - \sqrt{\scriptstyle e^2 -m^2} \, ) }
    $}}
    \end{overpic}
    \caption{Black hole charge and particle mass are set to $eQ=2$ and $\frac{m}{e}=0.2$. The temperature is varied from $QT = 0.100$ to $QT=0.025$ (blue lines), with the latter being nearest to the WKB result (red line).}
    \label{fig:spect-L}
  \end{subfigure}
  \hfill
  %
  \begin{subfigure}[b]{0.48\textwidth}
    \centering
    \begin{overpic}[width=\textwidth]{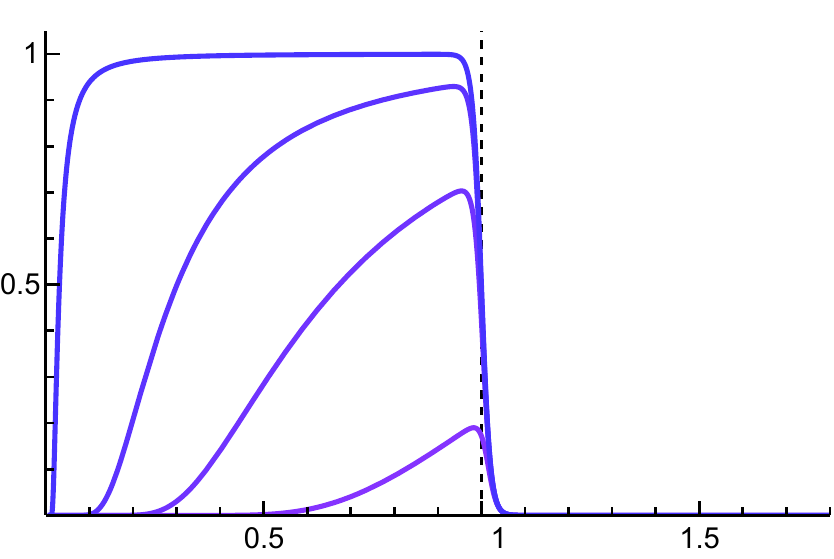}
    \put(96,7.5){$x$}
    \end{overpic}
    \caption{Black hole temperature and particle mass are set to $\frac{QT}{eQ} = 0.01$ and $\frac{m}{e} = 0.01$, which gives $Q_* / 2 \pi \approx 3000$. The charge is varied from $2$ to $5000$, with the latter being the most suppressed.}
    \label{fig:spect-R}
  \end{subfigure}
  \caption{The charged particle spectral emission rate for a large charged near-extremal black hole in units of the superradiant threshold frequency.}
  \label{fig:spect}
\end{figure}

The same is done for the spectrum \eqref{eq:spectfin} in figure \ref{fig:spect}, with the same values of $eQ, QT, \frac{m}{e}$ taken as before. In the left panel of \ref{fig:spect}, the temperature is varied, which shows the approach to the WKB result\footnote{
To obtain the WKB spectrum, we multiply the WKB transmission coefficient with the statistical factor, which blows up around the superradiant threshold frequency, as mentioned in the introduction. Since this problematic behavior is confined to a small interval that shrinks with temperature, we have replaced the statistical factor with a step function.
} \eqref{eq:spectWKB}. This plot also shows that the maximal emission \eqref{eq:spectmax} is achieved at frequencies close to the superradaint boundary. In the right panel of \ref{fig:spect}, the charge is varied between the two regimes of no suppression at $Q \ll Q_*$ and large suppression at $Q \gg Q_*$.

\section{Total emission and vacuum decay}\label{sec:total}

The total emission rate (at zero temperature) and the vacuum decay rate can now be computed from the zero temperature limit of the transmission coefficient, i.e. the WKB result \eqref{eq:TWKB}.

\subsection{Total emission and vacuum decay rates from the spectrum}\label{ss:Gamma-sp}

The vacuum decay rate was shown in subsection \ref{ss:vacrate} to be given in terms of the transmission coefficient by equation \eqref{eq:Gamma-t}
\begin{equation}\label{eq:Gamma-tcopy}
    \Gamma =
    \frac{1}{2\pi} \,
    \sum_{n=1}^\infty
    \frac{(-1)^{n+1}}{n} \,
    \sum_{\ell, m_\ell} \,
    \int_{m}^{e} d\omega \
    \mathcal{T}^n \, ,
\end{equation}
where we have used the fact that at $T=0$, the superradiant threshold simplifies to $e \phi_\text{h} = e$. The transmission coefficient at zero temperature was found in subsection \ref{ss:largeQ} in the superradiant interval in equation \eqref{eq:TWKB} which we also copy here
\begin{equation}\label{eq:TWKBcopy}
    \mathcal{T} =
    \exp \left[
        -2\pi Q
        \left( 2 \omega - e -
        \frac{ 2 \omega^2 - e \omega - m^2}
        {\sqrt{\scriptstyle \omega^2 -m^2}} +
        \frac{\ell (\ell + 1)}
        {2 Q^2 \sqrt{\scriptstyle e^2 - m^2} } \right)
        \right]
        \, .
\end{equation}
This equation shows that it factorizes into a frequency-dependent piece $\mathcal{T}_\omega$ and an $\ell$-dependent piece $\mathcal{T}_\ell$.

Let us first do the frequency integral in \eqref{eq:Gamma-tcopy}. The $\omega$-dependent function in the exponential in \eqref{eq:TWKBcopy} has a maximum at $\omega = e$ on this interval and is dominated by this value. When this function is large, the integral can be done using the saddle-point approximation. This gives
\begin{equation}\label{eq:Gamm-omegapiece}
    \int_{m}^{e} d\omega \
    \mathcal{T}_\omega^n =
    \frac{\sqrt{ \scriptstyle e^2 - m^2}}
    {4 \pi n Q
    \left(
    e \!-\!
    \sqrt{ \scriptstyle e^2 - m^2} \,
    \right)
    } \,
    e^{-2 \pi n Q
    \big( e -
    \sqrt{ \scriptstyle e^2 - m^2} \, \big)} \, .
\end{equation}
Since the first derivative is not zero at this point, this approximation replaces the integrand with an exponential function, not a Gaussian. Requiring that the width of this exponential not be too large gives the condition that the following parameter must be large
\begin{equation}
    \frac{1}{\sqrt{\scriptstyle 1 - \frac{m^2}{e^2}}} \,
    \frac{Q}{Q_*} \gg
    1 \, ,
\end{equation}
This shows that having $eQ \gg 1$ is not sufficient, instead $ Q \gg Q_*$ is needed. Another conclusion we can draw from this condition is that $m$ cannot be too close to $e$.

The following observation can be made about this calculation. The frequency-dependence in \eqref{eq:TWKBcopy} was found by extending the $a$ function to the entire frequency range \eqref{eq:a-m3}. If we had used the earlier equation for $a$ \eqref{eq:a-Tomegae} where only the linear in $Q \, \omega_\text{e}$ term was known, we would obtain the same result, since the saddle point approximation only needs the linear expansion around $\omega=e$.

Let us turn to the angular momentum sum in \eqref{eq:TWKBcopy}. At $eQ \gg 1 $, this can be evaluated using the Euler-Maclaurin formula which gives
\begin{equation}\label{eq:Gamma-lpiece}
    \sum_{\ell=0}^{\infty} \,
    \left( 2 \ell + 1 \right) \,
    \mathcal{T}_\ell^n =
    \frac{Q \sqrt{ \scriptstyle e^2 - m^2}}
    {\pi n} \, .
\end{equation}
The summand is a Gaussian in $\ell$. This approximation requires that the step between neighboring $\ell$ which is equal to one be small compared to the width of the Gaussian. This gives the following conditions
\begin{equation}
    \frac{1}
    {\sqrt{e Q} \,
    (1 - \frac{m^2}{e^2})^\frac{1}{4}} \ll 1 \, ,
\end{equation}
which is true whenever $eQ \gg 1$. Furthermore, the width of the Gaussian determines the maximal $\ell$ that contributes to the sum to be
\begin{equation}\label{eq:ellmax}
    \ell_\text{max} =
    (1 - \tfrac{m^2}{e^2})^\frac{1}{4} \,
    \sqrt{e Q} \, .
\end{equation}
Earlier (in equation \eqref{eq:ellWKBint} and when comparing equations \eqref{eq:a-Tomegae} and \eqref{eq:a-m3}) we had to take $\frac{\ell(\ell+1)}{e Q} \ll 1$, which could be a problem, because $\ell$ is unbounded. We now see that making this approximation is possible because all modes beyond \eqref{eq:ellmax} are not needed for computing the total rate.

Combining what we found for the frequency integral \eqref{eq:Gamm-omegapiece} and the angular momentum sum \eqref{eq:Gamma-lpiece} gives our final equation for the scalar vacuum decay rate and (its $n=1$ term) the total scalar emission rate at zero temperature for a large charged black hole that satisfies $Q \gg Q_*$
\begin{equation}\label{eq:Gammafin}
        \Gamma =
        \sum_{n=1}^\infty 
        \frac{(-1)^{n+1}}{n^3} \,
        \frac{e^2 - m^2}
        {8 \pi^3
        \left(
        e \!-\!
        \sqrt{ \scriptstyle e^2 - m^2} \,
        \right)
        } \,
        e^{-2 n \pi Q
        \big( e -
        \sqrt{ \scriptstyle e^2 - m^2} \, \big)} \, ,
\end{equation}
\begin{equation}\label{eq:emfin}
    \qquad \quad
        \frac{d \langle N \rangle}{dt} = \,
        \frac{e^2 - m^2}
        {8 \pi^3
        \left( e \!-\!
        \sqrt{ \scriptstyle e^2 - m^2} \, \right)} \,
        e^{-2 \pi Q \big( e -
        \sqrt{ \scriptstyle e^2 - m^2} \, \big)} \, .    
\end{equation}
When the emitted particle has a mass that is small compared to its charge $\frac{m}{e} \ll 1$, we can take the limit of these equations and find the
\begin{equation}\label{eq:Gammalim}
        \Gamma = \sum_{n=1}^\infty \,
        \frac{(-1)^{n+1}}{n^3} \,
        \frac{e^3}{4 \pi^2 m^2} \,
        e^{- \frac{n \pi m^2 Q}{e}} \, ,
\end{equation}
\begin{equation}\label{eq:emlim}
    \qquad \quad \
        \frac{d \langle N \rangle }{dt} =
        \frac{e^3}{4 \pi^2 m^2} \,
        e^{- \frac{\pi m^2 Q}{e}} \, .
\end{equation}
For an overview of the literature where this result was obtained using different methods, see Introduction \ref{sec:intro}.

Earlier, we mentioned that when the total emission rate is small, it will approximately be equal to the vacuum decay rate. We find that for a large charged black hole that is the case when $Q \gg Q_*$. In the opposite limit, when $1 \ll Q \ll Q_*$, the frequency-dependent piece of \eqref{eq:TWKBcopy} can be approximated by one and the integral can be done trivially. One can check that this leads to the following interesting relationship between these two rates
\begin{equation}
    \Gamma \approx
    \frac{\pi^2}{12}
    \frac{d \langle N \rangle}{dt}
    \, .
\end{equation}

\subsection{Vacuum decay from \texorpdfstring{AdS\textsubscript{2}}{AdS2}}\label{ss:Gamma-AdS2}

For the rest of this section, we will stick to discussing only the vacuum decay rate, with it being understood that the total emission rate at zero temperature is contained in its $n=1$ term.

The near-horizon region of a near-extremal Reissner--Nordström black hole is given by the $\text{AdS}_2 \times \mathcal{S}^2$ spacetime. Based on this fact, one would expect that a vacuum decay rate calculated in AdS$_2$ could be used to account for the full pair creation by this black hole. The imaginary part of the effective action in AdS$_2$ was determined in \cite{Pioline:2005pf} based on work from \cite{Comtet:1984mm}. To obtain from their result (equation 3.25) the scalar vacuum decay rate, we use equation \eqref{eq:Gamma-W}. The following is found\footnote{
Their equation 3.25 is off by a factor of $2$, which can be seen by taking the flat-space limit a comparing to the $2-$dimensional version of Schwinger's formula which they quote from \cite{Kim:2000un}. Furthermore, in their appendix A, they provide an alternative derivation which results in equation A.12 that does not include this mistake.
}
\begin{equation}\label{eq:GammaAdS2-1mode}
    \Gamma =
    \frac{V_{\text{AdS}_2}}{t} \,
    \frac{\lambda}{2 \pi Q^2} \,
    \sum_{n = 1}^\infty \,
    \frac{(-1)^{n+1}}{n} \,
    \left( 1 - \frac{1}{2 \pi n \lambda}  \right) \,
    e^{- 2 n \pi (e Q - \lambda )} \, .
\end{equation}
In this equation $V_{\text{AdS}_2}$ is the volume of AdS$_2$ after a cut-off is introduced. The parameter $\lambda$ is related to the conformal dimension of a charged scalar in AdS$_2$ and is given by\footnote{
To obtain equation \eqref{eq:GammaAdS2-1mode} we had to reintroduce the AdS$_2$ radius, which is equal to $r_+ \approx Q$ when it is a part of the Reissner--Nordström near-horizon region. To do this, we make the following two replacements $e \to eQ$ and $V_{\text{AdS}_2} \to V_{\text{AdS}_2} / Q^2$ in \eqref{eq:GammaAdS2-1mode}, and $\sqrt{e^2 - m^2} \to Q \sqrt{e^2 - m^2}$ in \eqref{eq:AdS2dim}.
}
\begin{equation}\label{eq:AdS2dim}
    \lambda = Q \sqrt{e^2 - m^2} \, .
\end{equation}
This result is obtained from the fact that the heat kernel is exactly known in this background. Therefore, it is exact even though it looks like a sum over instantons. Going forward, we will ignore the $\frac{1}{eQ}$ two-loop correction term to keep the order of this equation consistent with what we found earlier for Reissner--Nordström.

Let us try to reproduce the full vacuum decay rate \eqref{eq:Gammafin} from the AdS$_2$ equation \eqref{eq:GammaAdS2-1mode}. This can be done as follows. Equation \eqref{eq:GammaAdS2-1mode} accounts for the pair creation by one AdS$_2$ scalar of mass $m$. When dimensional reduction is performed on the $\mathcal{S}^2$ factor of the Reissner--Nordström near-horizon region, the four-dimensional scalar reduces to infinitely many two-dimensional scalars, each with their mass determined by the angular momentum of the parent mode. Thus, the pair creation of each mode in AdS$_2$ is obtained by making the following replacement in equation \eqref{eq:AdS2dim}
\begin{equation}
    \sqrt{Q^2 e^2 - Q^2m^2} \to
    \sqrt{Q^2 e^2 - Q^2m^2 - \ell (\ell+1) } \approx
    Q \sqrt{ e^2 - m^2} -
    \frac{\ell (\ell+1)}
    {2 Q \sqrt{\scriptstyle e^2 - m^2}} \, .
\end{equation}
where we have also expanded the square root as before in large charge $e Q \gg 1$. Summing over all AdS$_2$ scalars amounts to the same sum over angular modes that was done in equation \eqref{eq:Gamma-lpiece}. This results in the following scalar vacuum decay rate
\begin{equation}\label{eq:GammaAdS2fin}
    \Gamma =
    \frac{V_{\text{AdS}_2}}{t} \,
    \frac{e^2 - m^2}{2 \pi^2} \, 
    \sum_{n = 1}^\infty \,
    \frac{(-1)^{n+1}}{n^2} \,
    e^{-2 n \pi Q
    \big( e -
    \sqrt{ \scriptstyle e^2 - m^2} \, \big)} \, .
\end{equation}
When we take the small-mass limit of this equation, we find the following
\begin{equation}\label{eq:GammaAdS2lim}
    \Gamma =
    \frac{V_{\text{AdS}_2}}{t} \,
    \frac{e^2}{2 \pi^2} \,
    \sum_{n = 1}^\infty \,
    \frac{(-1)^{n+1}}{n^2} \,
    e^{- \frac{ n \pi m^2 Q}{e}} \, .
\end{equation}

Let us compare this AdS$_2$ result to the full Reissner--Nordström one given by equation \eqref{eq:Gammafin}. We will do this in the small-mass limit where this comparison is the cleanest. First, the volume $V_{\text{AdS}_2} $ is proportional to $t$, which cancels the factor of $\frac{1}{t}$ in \eqref{eq:GammaAdS2fin}. The volume is also proportional to the radial extension of this spacetime, which scales with $Q$, but also depends on where the arbitrary cut-off between the near-horizon region and the rest of the Reissner--Nordström spacetime is placed. Up to a numerical factor determined by this arbitrary cut-off, the vacuum decay rate determined from AdS$_2$ \eqref{eq:GammaAdS2lim} therefore scales like $ Q e^2 $ compared to the the exact rate \eqref{eq:Gammalim} which scales like $\frac{e^3}{m^2}$. This makes it clear that these are different functions of their parameters and that an AdS$_2$ analysis cannot recover the full near-extremal Reissner--Nordström rate.

To gain further insight into the cause of this discrepancy, let us rederive this result as follows.
To determine the full decay rate, we used the wave equation method, i.e. found it from the transmission coefficient given by \eqref{eq:TWKBcopy}.
We can try to obtain the AdS$_2$ rate \eqref{eq:GammaAdS2fin} in the same way.
As is well known, the AdS$_2$ of the near-horizon region can only account for modes with frequencies that are very close to the superradiant threshold $|\omega_\text{e}| \ll T $.
Thus, let us approximate this transmission coefficient by its values at $\omega = e$ in \eqref{eq:TWKBcopy}\footnote{
This agrees with the transmission coefficient one would find by working purely in AdS$_2$ and solving the wave equation there \cite{Kim:2008xv}.
}.
This results in
\begin{equation}\label{}
    \mathcal{T} =
    \exp \left[
    -2\pi Q
    \left( e - \sqrt{e^2  - m^2} -
    \frac{\ell (\ell + 1)}
    {2 Q^2 \sqrt{\scriptstyle e^2 - m^2} } \right)
    \right]
    \, .
\end{equation}
Since AdS$_2$ can only see frequencies that are close to the superradiant threshold, we will do the integral for the total rate from $\omega=e$ to a close-by cut-off frequency. After doing the angular momentum sum as well, this gives
\begin{equation}\label{}
    \Gamma =
    \frac{(e-\omega_\text{c}) Q \sqrt{ \scriptstyle e^2 - m^2}}{2 \pi^2} \,
    \sum_{k=1}^\infty 
    \frac{(-1)^{n+1}}{n^2} \,
    e^{-2 n \pi Q
    \big( e -
    \sqrt{ \scriptstyle e^2 - m^2} \, \big)} \, ,
\end{equation}
where $\omega_\text{c}$ is the AdS$_2$ cut-off frequency. Let us compare this in the small-mass limit to the AdS$_2$ result \eqref{eq:GammaAdS2lim} obtained from the effective action. If we take that $\omega_\text{c}$ scale with $e$, we find that these two have the same prefactor $ Q e^2 $ and are both determined up to an arbitrary numerical factor coming from a cut-off.

This calculation suggests two things. First, the AdS$_2$ analysis accounts for the modes that are close to the superradiant threshold frequency $\omega=e$ and thus it reproduces the correct leading-order exponential.
But because the range of modes that is covered is not sufficiently large, it us unable to yield the correct prefactor found in the full rate \eqref{eq:Gammafin}.
In particular, it only accounts for modes with $ \,|\omega_\text{e}| \ll T$ and therefore it is unable to give the full $\omega_\text{e}$ linear correction to the transmission coefficient that was required for the saddle-point approximation when doing the frequency integral in equation \eqref{eq:Gamm-omegapiece}.

\subsection{Vacuum decay from Schwinger's formula}\label{ss:Gamma-Schw}

Let us discuss one more method of determining the vacuum decay rate, which consists of using Schwinger's formula for pair production by an electric field in flat spacetime. This gives the most straightforward derivation of both equations \eqref{eq:Gammalim} and \eqref{eq:GammaAdS2lim} and will provide further insight into how they differ. We should note that this method is unable to reproduce the full \eqref{eq:Gammafin} and \eqref{eq:GammaAdS2fin}, but only their low-mass limits.

Schwinger's formula \cite{Schwinger:1951nm} gives the probability of scalar vacuum decay per unit spacetime volume in a background electric field $E(r)$ as follows
\begin{equation}\label{eq:Schw}
    \frac{d^3 \Gamma}{dV} =
    \frac{e^2 E^2(r)}{8 \pi^3}
    \sum_{n = 1}^\infty
    \frac{(-1)^{n+1}}{n^2}
    e^{- \frac{n\pi m^2}{e E(r)}} \, .
\end{equation}
The electric field of the Reissner--Nordström solution can be obtained from the vector potential \eqref{eq:vectpot} and is given by
\begin{equation}
    E(r) = \frac{Q}{r^2} \, .
\end{equation}
To obtain the Reissner--Nordström vacuum decay rate, we integrate Schwinger's formula over the space outside of the Reissner--Nordström horizon which reduces to the following integral
\begin{equation}\label{eq:GammaSchw-int}
    \Gamma =
    \frac{e^2 Q^2}{2 \pi^2} \,
    \sum_{n=1}^\infty \,
    \frac{(-1)^{n+1}}{n^2}
    \int_{r_+}^{\infty} \frac{dr}{r^2} \,
    e^{- \frac{n\pi m^2}{e Q} r^2} \, .
\end{equation}
The integral can be performed in terms of the error function \cite{Hiscock:1990ex} and then the $Q \gg Q_*$ limit can be taken, or it can directly be evaluated using the saddle-point approximation. This results in the following
\begin{equation}\label{eq:GammaSchwfull}
    \Gamma =
    \frac{e^3}{4 \pi^3 m^2} \,
    \sum_{n=1}^\infty \,
    \frac{(-1)^{n+1}}{n^3} \,
    e^{- \frac{n\pi m^2 Q}{e}} \, ,
\end{equation}
which exactly matches equation \eqref{eq:Gammalim}.

Let us redo this calculation, but working in the Reissner--Nordström near-horizon region $\text{AdS}_2 \times \mathcal{S}^2$. The volume of the sphere factor is given by
\begin{equation}
    V_{\mathcal{S}^2} =  4 \pi Q^2 \, ,
\end{equation}
while the volume of AdS$_2$ factor can written as follows
\begin{equation}
    V_{\text{AdS}_2} =
    \int \sqrt{- g_2} \, dt \, dr =
    t (r_\text{c} - r_+) \, .
\end{equation}
Furthermore, the electric field in AdS$_2$ takes the following constant value
\begin{equation}
    E(r) = \frac{1}{Q} \, .
\end{equation}
We can plug this electric field into Schwinger's formula and integrate over the spatial component of the near-horizon region, which amounts to the same integral as before, but only up to $r=r_\text{c}$. This results in
\begin{equation}\label{eq:GammaSchwAdS2}
    \Gamma =
    \frac{V_{\text{AdS}_2}}{t} \,
    \frac{e^2}{2 \pi^2} \,
    \sum_{n = 1}^\infty \,
    \frac{(-1)^{n+1}}{n^2} \,
    e^{- \frac{n \pi m^2 Q}{e}} \, ,
\end{equation}
which exactly matches the AdS$_2$ result, equation \eqref{eq:GammaAdS2lim}.

The main difference between these two results is not the fact that the latter is performed only up to the near-horizon cut-off radius but the fact that the electric field is approximated by a constant. If the \eqref{eq:GammaSchw-int} integral is performed using the saddle-point approximation, only the linear in $r-r_+$ correction to the electric field is needed to obtain the full result. Whether the integral stops at $r=r_\text{c}$ or goes up to $r=\infty$ does not make a difference. In the previous subsection, we found that the AdS$_2$ analysis does not provide the correct transmission coefficient for sufficiently many modes to account for the full decay rate. Here we find the spatial manifestation of this fact, which is that the near-horizon region does not spread out sufficiently far to include the linear corrections to the electric field relevant for calculating the full rate.

\section{Discussion}\label{sec:disc}

\subsubsection*{How does gravity enter the pair-creation rate?}

Let us give a more detailed discussion of what role gravity has in vacuum pair creation by a charged black hole. To do so, let us compare a charged sphere with radius $r_+$ and no gravitational field (it has a small mass) and the charged black hole. We will refer to these two as the flat-space and curved-space calculations, respectively. Note that while the sphere and black hole have the same Coulombic electric field, the effective potential in the flat-space calculation does not have the redshift factor $f$ multiplying the $m^2$ term \eqref{eq:Veff}.

Gravity shows up in two places. First, let us compare the condition that the electric field must satisfy for there to exist a superradiant interval, which can be determined from equation \eqref{eq:omegacond}. In flat space, this condition reads $2 m \leq e \phi_\text{h}$, versus the one in curved space $m \leq e \phi_\text{h}$. The reason for the absence of an $m$ in the latter case is the fact that $f(r_+)=0$. The resulting superradiant interval is $m \leq \omega \leq e \phi_\text{h} - m$ in flat space versus $m \leq \omega \leq e \phi_\text{h} $ in curved space. Therefore, gravity makes it easier to create pairs by red-shifting the particle mass to zero near the horizon, making this process less costly energy-wise.

Secondly, in the curved space calculation, the effective potential contains $G$-dependent terms in $f$, and as a result corrections in $G$ enter the emission spectrum, the total emission rate, and the vacuum decay rate. As an example, let us focus on the total scalar emission rate, and examine it in detail. It can be found in equation \eqref{eq:emfin}. If we restore $G$ in this equation, using $r_+ = \sqrt{G} Q$ we can rewrite this equation as follows
\begin{equation}\label{eq:disc-emrt}
    \frac{d \langle N \rangle}{dt} =
    \frac{e^3 Q^3}
    {4 \pi^3 m^2 r_+^3}
    \left( \tfrac{1}{2} \!+\!
    \sqrt{  \tfrac{1}{4} \!-\!
    \textcolor{blue}{\tfrac{G m^2}{4e^2}}} \, \right)
    \left( 1 \!-\!
    \textcolor{purple}{\tfrac{G m^2}{e^2}} \right) 
    \text{exp} \! \! \left[
    { - \frac{\pi \, m^2 r_+^2}{e Q}
    \frac{1}
    {\left( \tfrac{1}{2} \!+\!
    \sqrt{ \tfrac{1}{4} \!-\!
    \textcolor{blue}{\frac{G m^2}{4e^2}} } \, \right)}
    } \right] \, .
\end{equation}
This makes it clear that setting $G=0$, while keeping the sphere/hole size $r_+$ fixed, indeed results in the flat-space result, which is what one would obtain by integrating Schwinger's pair creation rate (equation \eqref{eq:Schw}) over the space outside of the charged sphere. This also coincides with the small-mass limit, which is consistent with the fact that the small quantity is really $\frac{G m^2}{e^2}$. Furthermore, one can trace the origin of these corrections back to two terms in the effective potential. The terms in blue in \eqref{eq:disc-emrt} come from the Newtonian $\frac{GM}{r}$ term in \eqref{eq:Veff}, while the term in purple can be traced back to the relativistic correction $\frac{GQ^2}{r^2}$.

\subsubsection*{Future directions}

Recent work done in \cite{Bai:2023hpd,Brown:2024ajk,Maulik:2025hax,Emparan:2025qqf,Biggs:2025nzs,Lin:2025wof,Emparan:2025sao,Betzios:2025sct,Rakic:2025svg,Luo:2026epp} consists of deriving the emission spectra of near-extremal black holes and determining quantum-gravitational corrections to these spectra using AdS$_2$/CFT$_1$ near-horizon holography. This involves using CFT$_1$ correlators which are defined precisely around the superradiant threshold frequency. Furthermore, the quantum-corrected spectra are obtained from Schwarzian-corrected correlators \cite{Mertens:2022irh}, with the corrections showing up at frequencies even closer to the threshold. This shows the importance of having a bulk-derived spectrum that, unlike the WKB spectrum, applies around the threshold frequency, to which these holographic calculations can then be matched. Thus, the semi-classical spectrum determined here \eqref{eq:spectfin} can serve as a basis for such a holographic analysis of a large charged near-extremal black hole.

We also showed that the vacuum decay rate of a scalar field in a near-extremal Reissner--Nordström background at large charge \eqref{eq:Gammafin} cannot be fully reproduced from its near-horizon region using the AdS$_2$ rate of \cite{Pioline:2005pf}, and instead \eqref{eq:GammaAdS2fin} is obtained.
This motivates revisiting the calculation of the effective action of a charged scalar in Reissner--Nordström with the goal of understanding how the AdS$_2$ result, which was also obtained from an effective action, embeds into this calculation.
What makes the effective action formalism attractive is the fact that it is more suitable for calculating the corrections coming from quantum fluctuations of the background fields, here the vector potential and the metric.
Such corrections were obtained for the AdS$_2$ effective action by \cite{Brown:1988kg} based on the formalism developed in \cite{Coleman:1980aw} (see also Appendix A of \cite{Pioline:2005pf}).
Likewise, the quantum-gravitational corrections to the Reissner--Nordström effective action studied in \cite{Brown:2024ajk} are based on the same formalism.
The fact that these rely on near-extremality and the resulting AdS$_2$ structure of the near-horizon region makes pursuing the question of the discrepancy that we found all the more valuable.

\subsection*{Acknowledgements}\label{acknowl}

It is a pleasure to thank Mukund Rangamani for the stimulating discussions we had over the course of this work. I was supported by funds from the University of California.


%
\bibliographystyle{JHEP}
\bibliography{evapIIa}

\end{document}